\documentclass[a4paper,]{lipics-v2021}
\nolinenumbers
\usepackage{amsmath,amssymb}
\usepackage{graphicx}
\usepackage{MnSymbol}
\usepackage{tikz}
\usetikzlibrary{arrows.meta,calc}

\newcommand{\tset}{\Theta}
\newcommand{\REC}{\ensuremath{\mathrm{REC}}}

\definecolor{graphink}{RGB}{42,49,58}
\definecolor{vertexBlue}{RGB}{30,100,185}
\definecolor{faceOrange}{RGB}{190,103,31}
\definecolor{cyclepink}{RGB}{176,55,71}
\definecolor{ink}{RGB}{35,47,57}
\definecolor{insideTeal}{RGB}{14,129,133}
\definecolor{cycleRed}{RGB}{172,57,68}

\tikzset{
	gedge/.style={line width=1.15pt,draw=graphink},
	garrow/.style={draw=graphink,-{Stealth[length=2.9mm,width=2.3mm]},line width=1.35pt},
	carrow/.style={draw=cyclepink,-{Stealth[length=2.9mm,width=2.3mm]},line width=1.55pt},
	vassign/.style={draw=vertexBlue,densely dotted,line width=1.8pt},
	fassign/.style={draw=faceOrange,dashed,line width=1.6pt},
}
\newcommand{\basicsquare}{
	\draw[gedge] (0,0) rectangle (2,2);
	\node[draw=faceOrange!80,fill=faceOrange!12,circle,minimum size=7mm,inner sep=0pt,font=\small,text=faceOrange] at (1,1) {$f$};
	\foreach \x/\y in {0/0,2/0,2/2}{\filldraw[fill=white,draw=graphink,line width=.9pt] (\x,\y) circle (.09);}
	\filldraw[fill=black!15,draw=graphink,line width=.9pt] (0,2) circle (.09);
	\node[font=\footnotesize,anchor=south east] at (-.06,2.12) {$v_0$};
	\node[font=\footnotesize,anchor=south west] at (2.06,2.12) {$v_1$};
	\node[font=\footnotesize,anchor=north west] at (2.10,-.10) {$v_2$};
	\node[font=\footnotesize,anchor=north east] at (-.09,-.10) {$v_3$};
}
\newcommand{\cyclearrows}{
	\draw[carrow] (.45,2)--(.90,2);
	\draw[carrow] (2,1.57)--(2,1.12);
	\draw[carrow] (1.57,0)--(1.12,0);
	\draw[carrow] (0,.45)--(0,.90);
}
\newcommand{\acyclicarrows}{
	\draw[garrow] (1.57,2)--(1.12,2);
	\draw[garrow] (2,1.57)--(2,1.12);
	\draw[garrow] (1.57,0)--(1.12,0);
	\draw[garrow] (0,.45)--(0,.90);
}
\newcommand{\commonvertexmatches}{
	\fill[vertexBlue] (1,0) circle (.048);
	\draw[vassign] (1,-.035) .. controls (1.15,-.32) and (1.80,-.32) .. (1.94,-.045);
	\fill[vertexBlue] (0,1) circle (.048);
	\draw[vassign] (-.04,1) .. controls (-.33,.83) and (-.33,.30) .. (-.045,.06);
}

\newcommand{\ktile}[2]{B_{#2,#2}\left(#1\right)}

\newcommand{\wallglyph}[4]{
    \tikz[
    baseline=-0.5ex,
    x=0.48em, y=0.48em,
    line width=0.65pt,
    line cap=round
    ]{
        \useasboundingbox (-1.15,-1.15)
        rectangle (1.15,1.15);
        \ifnum#1=1 \draw (0,0)--(-1,0); \fi
        \ifnum#2=1 \draw (0,0)--(1,0);  \fi
        \ifnum#3=1 \draw (0,0)--(0,1);  \fi
        \ifnum#4=1 \draw (0,0)--(0,-1); \fi
    }
}

\newcommand{\WallH}{\wallglyph{1}{1}{0}{0}}
\newcommand{\WallV}{\wallglyph{0}{0}{1}{1}}

\newcommand{\TN}{\wallglyph{1}{1}{0}{1}}
\newcommand{\TS}{\wallglyph{1}{1}{1}{0}}
\newcommand{\TE}{\wallglyph{1}{0}{1}{1}}
\newcommand{\TW}{\wallglyph{0}{1}{1}{1}}

\newcommand{\CNW}{\wallglyph{0}{1}{0}{1}}
\newcommand{\CNE}{\wallglyph{1}{0}{0}{1}}
\newcommand{\CSW}{\wallglyph{0}{1}{1}{0}}
\newcommand{\CSE}{\wallglyph{1}{0}{1}{0}}

\newcommand{\FourJ}{\wallglyph{1}{1}{1}{1}}

\newcommand{\DDarm}[3]{
    \ifnum#1=0\relax\else
    \draw (0,0)--(#2,#3);
    \ifnum#1=1\relax
    \draw
    ({0.36*#2-0.18*#3},{0.36*#3+0.18*#2})
    -- ({0.64*#2},{0.64*#3})
    -- ({0.36*#2+0.18*#3},{0.36*#3-0.18*#2});
    \else
    \draw
    ({0.64*#2-0.18*#3},{0.64*#3+0.18*#2})
    -- ({0.36*#2},{0.36*#3})
    -- ({0.64*#2+0.18*#3},{0.64*#3-0.18*#2});
    \fi
    \fi
}

\newcommand{\DD}[4]{
    \tikz[
    baseline=-0.5ex,
    x=0.75em, y=0.75em,
    line width=0.65pt,
    line cap=round,
    line join=round
    ]{
        \useasboundingbox (-1.15,-1.15)
        rectangle (1.15,1.15);
        \DDarm{#1}{-1}{0}
        \DDarm{#2}{1}{0}
        \DDarm{#3}{0}{1}
        \DDarm{#4}{0}{-1}
    }
}

\title{Recognizable Picture Languages Are Closed
    under Iterated Horizontal and Vertical Concatenation}

\titlerunning{Closure under Iterated Concatenation}

\author{Stefano Crespi Reghizzi}
{DEIB, Politecnico di Milano, Italy
    \and CNR-IEIIT, Italy}
{stefano.crespireghizzi@polimi.it}
{https://orcid.org/0000-0001-5061-7402}
{}

\author{Pierluigi San Pietro}
{DEIB, Politecnico di Milano, Italy
    \and CNR-IEIIT, Italy}
{pierluigi.sanpietro@polimi.it}
{https://orcid.org/0000-0002-2437-8716}
{}

\authorrunning{S. Crespi Reghizzi and P. San Pietro}

\Copyright{Stefano Crespi Reghizzi and Pierluigi San Pietro}



\hideLIPIcs

\begin{document}

\maketitle

\begin{abstract}
Recognizable picture languages, defined by tiling systems, generalize regular word languages to two dimensions. Whether this family is closed under iterated horizontal and vertical concatenation (C-closure) has remained a long-standing open problem that we positively answer by connecting picture-language theory with the theory of slicible (guillotine) rectangulations.

We extend the characterization of slicible rectangulations by acyclic channel graphs to rectangulations containing four-way junctions, showing that slicibility is equivalent to the existence of an acyclic resolution of the channel graph. We also prove that the language of acyclic directed grid graphs is recognizable, using planar duality and locally checkable decorations. A fixed local block construction then relates the channel graphs of rectangulations to directed grid graphs, establishing the recognizability of slicible floorplan pictures.

Finally, using a correspondence between two representations of floorplans and an existing reduction, we conclude that the C-closure of every recognizable picture language is recognizable.
\end{abstract}

\section{Introduction}
We connect three traditionally distinct research    areas dealing with rectangular objects: picture
    languages, floorplans (a.k.a. rectangular partitions or rectangulations), and rectangular grid graphs.
    By combining and extending results in these areas, we resolve the long-standing open problem of whether
    recognizable picture languages are closed under iterated horizontal and vertical concatenation~\cite{GiammarresiR1992,DBLP:journals/tcs/Simplot99}.

A  rectangular array of letters from a finite alphabet is called a picture, and sets thereof are picture  languages. A leading model is the family defined by tiling systems, named \REC\ in \cite{GiammRestivo1997}.
Similar pictures were also introduced  as computing devices by Wang~\cite{Wang1961ProvingTB}. Their foundation within formal language and automata theory in \cite{GiammRestivo1997},  extends in 2D the classic definition (e.g. in~\cite{Eilenberg74}) of regular word languages by means of the homomorphism (alphabetic projection) of a local language. Thus,  \REC\ is  the  projection of the family of local picture languages, which are defined by two-by-two tiles over a finite alphabet.

 Equivalent definitions by different models have followed: by one-sweep cellular automata~\cite{Inoue1994Characterization}, by vertical and horizontal domino tiles~\cite{DBLP:journals/tcs/LatteuxS97}, and by monadic second-order logic~\cite{DBLP:journals/iandc/GiammarresiRST96}. Recognition has also been implemented via Boolean satisfiability (SAT)~\cite{DBLP:journals/pr/PradellaC08}.
The  complexity of picture recognition was studied in~\cite{Lindgren1998Complexity}.

\REC\ has nice closure properties: under union, intersection, horizontal (H) and vertical (V) concatenation, and under various transformations. One extension of the positive Kleene star operation is obtained by iterating H- and V-concatenations of pictures belonging to a base
language. Closure of \REC\ under this operation, called \emph{C-closure}, is established in this paper.

Notice that the generative power of C-closure sits in between that of the iterations of H- and V-concatenation (column and row closure) and that of
the most general extension of Kleene star, the \textit{tiling} (T) \textit{closure} (introduced in~\cite{DBLP:journals/tcs/Simplot99}), which generates all the pictures that are tiled, without gaps or overlaps, by pictures in the base language. The \REC\ family is closed under column and row closure~\cite{GiammRestivo1997} and also under T-closure~\cite{DBLP:journals/tcs/Simplot99}.

It is obvious that the internal structure of a picture obtained by any of these closures of a base language is a rectangular partition (a.k.a. rectangulation) where each atomic rectangle belongs to the base language. But the rectangulations permitted by T-closure include also patterns impossible for C-closure~\cite{DBLP:journals/tcs/Simplot99}.
The challenge was to decide if the rectangulations that exclude such patterns can be defined by a tiling system.

\emph{Floor planning and rectangulations}.
Our proof of closure of \REC\ under C-closure draws on results from floorplanning studies motivated by computer-aided VLSI design. A floorplan is a rectangular dissection of an enveloping rectangle into finitely many nonoverlapping rectangles by H and V line segments (see, e.g.,~\cite{DBLP:reference/crc/Sur-Kolay08} and the recent survey~\cite{DBLP:journals/combtheory/AsinowskiCFF25}). To prevent confusion, we call these geometric
partitions \emph{rectangulations} and reserve \emph{floorplan pictures} for their
representation  as arrays of letters.
Attention to the relations between floorplans and closure operations on picture languages is recent~ \cite{DBLP:conf/dlt/CrespiReghizziRSP26}.

In most floorplanning studies, a significant restriction motivated by computer-aided design requirements is that rectangulations must be \textit{triangulated},%
\footnote{The name follows from the triangular form of the faces of the contact graph of the rectangles.}
 meaning that four rectangles cannot share a vertex.
 In other words, four-way junctions are excluded, whereas they are permitted in C- and T-closures.
The rectangulations corresponding to C-closure are called \textit{slicible} or guillotine.
A well-known obstruction to slicibility is the \textit{windmill} pattern.

The slicing theorem~\cite{DBLP:reference/crc/Sur-Kolay08} for triangulated rectangulations is our starting point. It concerns  a planar digraph associated with a rectangulation, called \textit{channel graph}, and neatly characterizes slicibility: the channel graph is acyclic if and only if the rectangulation is slicible.
The nodes of the channel graph are the maximal internal wall segments  called \emph{channels}.
 An arc $(a,b)$ expresses a precedence constraint requiring channel $a$ to be cut before channel $b$.
	When the graph is acyclic, these constraints induce a partial order of cuts.

\textit{Rectangulations, floorplan pictures and grid graphs}.
The slicing theorem concerns rectangulations, 	but we need to apply it to their representations as pictures. In particular,  we reify the geometrical wall segments (channels) by means of reserved symbols arranged along rows and columns.
We use two variants: in the new \textit{thin wall}  representation, adjacent rooms share a single row or column of wall pixels. In the \textit{double wall} representation of~\cite{DBLP:conf/dlt/CrespiReghizziRSP26}, each room has its own contour, so that two rows or columns
of wall pixels separate adjacent rooms.
In both variants, room interiors are filled with neutral blank symbols.
The languages of valid floorplan pictures in both representations are local, while
recognizing slicibility requires suitable auxiliary information, which we construct in Section~\ref{sec:main_results}.

To lift the slicing theorem~\cite{DBLP:reference/crc/Sur-Kolay08} to floorplan pictures, we use directed grid graphs, i.e., digraphs whose vertices are the points of a rectangular grid and whose arcs join adjacent points, as an intermediate representation. We encode such graphs as pictures in which each pixel represents a vertex and specifies the directions of its connections to neighboring pixels, following an encoding inspired
by~\cite{DBLP:conf/lata/BorchertR07}.
In Theorem~\ref{thm:grid-dag-rec}, we prove that the language $L_{\mathrm{dag}}$ of valid encodings of acyclic grid digraphs is recognizable. The proof uses locally checkable decorations based on planar graph duality and is related to the tree--matching correspondence of Temperley, as formulated by~\cite{KenyonProppWilson2000}.

To extend the slicing theorem to non-triangulated rectangulations, each four-way junction is resolved into two virtual opposite three-way junctions (called T-junctions) by choosing either horizontal or vertical continuation: the chosen wall continues straight through the junction, while the two branches of the orthogonal wall terminate there.
The resolution changes only the decomposition into channels, not the geometry of the rectangulation.
We prove that a rectangulation is slicible if and only if some resolution has an acyclic channel graph.

We then bridge the gap between the channel graphs of rectangulations and the grid digraphs of Theorem~\ref{thm:grid-dag-rec}.
We mark selected wall pixels to identify the channels and replace each pixel by a fixed $3\times3$ block of directed labels.
The resulting grid digraph is acyclic if and only if the resolved channel graph is acyclic.
Together with the recognizability of $L_{\mathrm{dag}}$,
this construction allows us to prove Theorem~\ref{thm:slic-rec}, stating that the language of slicible thin-wall floorplan pictures belongs to $\mathrm{REC}$.

\textit{Closure of $\REC $ under concatenation closure}.
To obtain our final result we adapt to our representation of rectangulations  a conditional theorem from~\cite{DBLP:conf/dlt/CrespiReghizziRSP26} that says that if the language of slicible floorplans is recognizable then the C-closure of any recognizable picture language is in $\REC $.

\textit{Paper organization}.
Section~\ref{sec:background} recalls the
necessary background.
Section~\ref{sec:recognizabilityAcyclicGridGraphs}
develops the graph-theoretic tools, including
the recognizability of acyclic grid graphs
and the characterization of slicible rectangulations.
Section~\ref{sec:thinRepresentation}
introduces the local picture representation
of rectangulations.
Section~\ref{sec:main_results}
establishes the recognizability of slicible
floorplan pictures and proves closure of
$\REC$ under C-closure.
Section~\ref{sec:conclusion}
concludes.
Appendix~\ref{app:tables} collects the symbol tables and describes thin floorplan pictures by regular expressions for their rows and columns.

\section{Background}\label{sec:background}
\subsection{Pictures}
We recall the essential concepts and notations for picture languages~\cite{GiammRestivo1997}. A \emph{picture} is a rectangular array of letters over a finite alphabet, say $\Sigma$.

The set of pictures of size $(m,n)$  is denoted by $\Sigma^{m,n}$, and the set of nonempty finite pictures  by $\Sigma^{++}$. A \emph{(picture) language}   is a subset of $\Sigma^{++}$. For a picture $p$, we denote by $|p|_{\mathrm{row}}$ and $|p|_{\mathrm{col}}$ its numbers of rows and columns.
The \emph{horizontal} or \emph{$H$-concatenation} of two pictures $p$ and $q$, $p \overt q$, is  defined if $|p|_{row}=|q|_{row}$, resulting in a picture of size $(|p|_{row},|p|_{col}+|q|_{col})$.
The \emph{vertical} or \emph{$V$-concatenation}  $p \ominus q$ is defined symmetrically.
Each concatenation is associative and  naturally extends to languages.

\noindent The \emph{tiling} \emph{closure} (T-closure) $L^{++}$ of a language $L$ is the set $\left\{ p\in\Sigma^{++} \mid \exists \text{ a tiling of  } p \text{ with } L\right\}.$
Intuitively, $L^{++}$ is the set  of all  pictures that can be exactly tiled, i.e., paved without gaps or overlaps, with pictures in $L$.

\noindent The \emph{concatenation closure} (\emph{C-closure}) $L^{\ominus\overt +}$,  of a language $L$ is the smallest language that includes $L$ and is  closed under both $H$- and $V$-concatenations.

Tilings are often depicted  as rectangular partitions, e.g., this tiling is called a \textit{windmill}

\begin{tabular}{c}
	\scalebox{0.4}{
		\begin{tikzpicture}[x=1cm,y=0.7cm,line cap=round]
			\foreach \r in {1,2,3,4}{
				\foreach \c in {0,1,2,3,4,5}{
					\coordinate (\r\c) at (\c,-\r);
				}
			}

			\draw (11) -- (41);
			\draw (12) -- (32);
			\draw (23) -- (43);
			\draw (14) -- (44);

			\draw (11) -- (14);
			\draw (22) -- (24);
			\draw (31) -- (33);
			\draw (41) -- (44);
		\end{tikzpicture}
	}
\end{tabular}\quad
and this one is a \textit{slicible} or guillotine decomposition: \;

\begin{tabular}{c}
	\scalebox{0.4}{
		\begin{tikzpicture}[x=1cm,y=0.7cm,line cap=round]
			\foreach \r in {1,2,3,4}{
				\foreach \c in {0,1,2,3,4,5}{
					\coordinate (\r\c) at (\c,-\r);
				}
			}

			\draw (11) -- (41);
			\draw (12) -- (42);
			\draw (23) -- (43);
			\draw (14) -- (44);

			\draw (11) -- (14);
			\draw (22) -- (24);
			\draw (32) -- (33);
			\draw (41) -- (44);
		\end{tikzpicture}
	}
\end{tabular}

The  inclusions  $
L \subseteq L^{\ominus\overt +}\subseteq   L^{++}$
hold for any language $L$ and are proper in some cases, e.g., if the only tiling with $L$ of a picture $p$ is the above windmill, then $p\in L^{++}\setminus L^{\ominus\overt +}.$

\noindent \textit{Local and Recognizable Languages.}
The set of all $2 \times 2$ subpictures of a picture $p$
is denoted $\ktile{p}{2}$; its elements are called \emph{tiles}.
A picture $p$ surrounded by a border of the reserved symbol \# is called \emph{bordered} and is denoted $\widehat{p}$;
it has size $(|p|_{row}+2,\,|p|_{col}+2)$.
Bordering naturally extends to a language.

Given a tile set $\tset \subseteq (\Sigma\cup\{\#\})^{2,2}$, let $L(\tset)$ denote the language $\{\,p \in \Sigma^{++} \mid \ktile{\widehat{p}}{2} \subseteq \tset \,\}$, i.e., every $2 \times 2$ subpicture of bordered picture $\widehat{p}$ belongs to $\tset$.
This causes the tiles to overlap, rather than just cover $p$ as in the definition of T-closure.
A language $L\subseteq \Sigma^{++}$ is \emph{local} if there is a tile set $\tset \subseteq (\Sigma\cup\{\#\})^{2,2}$ such that $L=L(\tset)$.

A \emph{tiling system} (TS) is a quadruple $(\Sigma,\Gamma,\tset,\pi)$ where
$\Sigma$ and $\Gamma$ are respectively the \emph{terminal} and \emph{local} alphabets,
$\tset\subseteq(\Gamma\cup\{\#\})^{2,2}$ is a finite set of tiles,
and $\pi:\Gamma\to \Sigma$ is a projection (extended homomorphically to pictures).
A language $L\subseteq \Sigma^{++}$ is \emph{recognized} by such a $TS$ if
$L=\pi(L(\tset))$, i.e., $L$ is the projection of the local language defined by the tile set.
The family of all \emph{tiling recognizable} languages is denoted by \REC. It strictly includes all local languages and it enjoys many closure properties, notably under union, intersection, letter-to-letter projection and its inverse, $H$- and $V$-concatenation, and T-closure~\cite{GiammRestivo1997,DBLP:journals/tcs/Simplot99}, but not under complement~\cite{GiammRestivo1997}.

\subsection{Rectangulations and channel graphs}

A \emph{rectangulation} is a partition of a rectangle into finitely many rectangular rooms by horizontal and vertical wall segments (e.g., in~\cite{DBLP:reference/crc/Sur-Kolay08} and for a recent survey~\cite{DBLP:journals/combtheory/AsinowskiCFF25}).
 We reserve the term \emph{floorplan picture} for a symbolic encoding of a rectangulation.

As said, most treatments of rectangulations exclude four-way junctions, requiring every internal junction to be a T-junction. Such rectangulations are called \emph{triangulated}. In this paper, we also allow four-way junctions, unless explicitly stated otherwise.

A rectangulation is \emph{slicible} if it can be obtained by recursively dividing rectangles into two parts using horizontal or vertical cuts extending from one side of the current rectangle to the opposite side.

The next definition applies to triangulated rectangulations~\cite{DBLP:reference/crc/Sur-Kolay08} (to be later generalized).
A \emph{channel} is a maximal  internal wall segment, possibly passing through T-junctions.
In particular, a channel may have endpoints on the external contour, but the contour itself is not part of any channel.

At a T-junction, the channel continuing straight through the junction is known as the \emph{crosspiece}, while the channel terminating there is called the \emph{base}. Thus each internal T-junction determines a pair of (orthogonal) channels, consisting of a crosspiece and a base.
The \emph{channel graph} of a (triangulated) rectangulation is the digraph whose vertices are its channels. For every T-junction with crosspiece $c$ and base $c'$, the graph contains an arc $c\to c'$.
This arc expresses the precedence of the crosspiece over the base: in a slicing decomposition, the cut producing the crosspiece must precede the cut producing the base.
For triangulated rectangulations, the \textit{slicing theorem}~\cite{DBLP:reference/crc/Sur-Kolay08} states that a rectangulation is slicible if and only if its channel graph is acyclic.

Fig.~\ref{fig:channel-graph-example}  shows a triangulated slicible rectangulation.
Fig.~\ref{fig:windmill-channel-graph},  shows a triangulated rectangulation containing a \emph{windmill}: four channels arranged so that each is the crosspiece of a T-junction whose base is the next channel, cyclically.
They therefore induce a directed cycle in the channel graph (right), and consequently  the rectangulation is not slicible.
Fig.~\ref{fig:windmill} shows that windmills may occur also in a larger picture, preventing slicibility.

\begin{figure}[t]
    \centering

    \begin{minipage}[t]{0.32\linewidth}
        \centering
        \resizebox{\linewidth}{!}{
            \begin{tikzpicture}[
                scale=0.80,
                x=0.90cm, y=0.90cm,
                line cap=round, line join=round,
                >=Stealth,
                wall/.style={line width=0.85pt},
                channelname/.style={font=\small},
                graphnode/.style={
                    draw,circle,minimum size=8mm,
                    inner sep=0pt,font=\small
                },
                graphedge/.style={
                    ->,line width=0.75pt,
                    shorten >=1pt,shorten <=1pt
                }
                ]
                \draw[wall] (0,0) rectangle (4.4,3.0);
                \draw[wall] (2.2,0) -- (2.2,3.0);
                \draw[wall] (0,1.05) -- (2.2,1.05);
                \draw[wall] (2.2,2.05) -- (4.4,2.05);

                \node[channelname,anchor=west]
                at (2.30,0.48) {$c_1$};
                \node[channelname,anchor=south]
                at (1.1,1.09) {$c_2$};
                \node[channelname,anchor=south]
                at (3.3,2.09) {$c_3$};
                \node[font=\small] at (2.2,-0.48)
                {(a) Floorplan};

                \node[graphnode] (c1) at (7.05,2.60) {$c_1$};
                \node[graphnode] (c2) at (5.90,0.90) {$c_2$};
                \node[graphnode] (c3) at (8.20,0.90) {$c_3$};
                \draw[graphedge] (c1) -- (c2);
                \draw[graphedge] (c1) -- (c3);
                \node[font=\small] at (7.05,-0.48)
                {(b) Channel graph};
            \end{tikzpicture}
        }
        \caption{A slicible rectangulation with three
            channels and its acyclic channel graph.
            }
        \label{fig:channel-graph-example}
    \end{minipage}
    \hfill
    \begin{minipage}[t]{0.32\linewidth}
        \centering
        \resizebox{\linewidth}{!}{
            \begin{tikzpicture}[
                scale=0.80,
                x=0.90cm, y=0.90cm,
                line cap=round, line join=round,
                >=Stealth,
                wall/.style={line width=0.85pt},
                windmillwall/.style={line width=1.25pt},
                channelname/.style={font=\small},
                graphnode/.style={
                    draw,circle,minimum size=8mm,
                    inner sep=0pt,font=\small
                },
                graphedge/.style={
                    ->,line width=0.75pt,
                    shorten >=1pt,shorten <=1pt
                }
                ]
                \draw[wall] (0,0) rectangle (4.4,3.0);
                \draw[windmillwall]
                (1.467,3.0) -- (1.467,1.0);
                \draw[windmillwall]
                (1.467,2.0) -- (4.4,2.0);
                \draw[windmillwall]
                (2.933,2.0) -- (2.933,0.0);
                \draw[windmillwall]
                (0,1.0) -- (2.933,1.0);

                \node[channelname,anchor=west]
                at (1.54,2.63) {$c_1$};
                \node[channelname,anchor=south]
                at (3.66,2.08) {$c_2$};
                \node[channelname,anchor=west]
                at (3.03,0.45) {$c_3$};
                \node[channelname,anchor=south]
                at (0.73,1.08) {$c_4$};
                \node[font=\small] at (2.2,-0.48)
                {(a) Floorplan with windmill};

                \node[graphnode] (c1) at (6.00,2.46) {$c_1$};
                \node[graphnode] (c2) at (8.08,2.46) {$c_2$};
                \node[graphnode] (c3) at (8.08,0.54) {$c_3$};
                \node[graphnode] (c4) at (6.00,0.54) {$c_4$};
                \draw[graphedge] (c1) -- (c2);
                \draw[graphedge] (c2) -- (c3);
                \draw[graphedge] (c3) -- (c4);
                \draw[graphedge] (c4) -- (c1);
                \node[font=\small] at (7.04,-0.48)
                {(b) Channel graph};
            \end{tikzpicture}
        }
        \caption{A non-slicible rectangulation containing
            a windmill; its channel graph
            forms the cycle
            $c_1\to c_2\to c_3\to c_4\to c_1$.}
        \label{fig:windmill-channel-graph}
    \end{minipage}
        \hfill
    \begin{minipage}[t]{0.32\linewidth}
        \begin{tikzpicture}[
            scale=0.70,
            x=0.50cm,y=-0.35cm,
            line cap=round,line join=round
            ]

            \fill[white] (0,0) rectangle (12,8);

            \fill[black!10] (2,3) rectangle (4.5,5);
            \fill[black!10] (7.5,3) rectangle (10,5);

            \draw[thick] (0,0) rectangle (12,8);

            \draw[thick] (0,1) -- (12,1);
            \draw[thick] (0,7) -- (12,7);

            \draw[thick] (1.4,0) -- (1.4,1);
            \draw[thick] (5.7,0) -- (5.7,1);
            \draw[thick] (9.3,0) -- (9.3,1);

            \draw[thick] (1.3,7) -- (1.3,8);
            \draw[thick] (5.1,7) -- (5.1,8);
            \draw[thick] (10.7,7) -- (10.7,8);

            \draw[thick] (6,1) -- (6,5);

            \draw[very thick] (0,3) -- (4.5,3);
            \draw[very thick] (2,3) -- (2,7);
            \draw[very thick] (4.5,1) -- (4.5,5);

            \draw[very thick] (7.5,3) -- (12,3);
            \draw[very thick] (10,3) -- (10,7);
            \draw[very thick] (7.5,1) -- (7.5,5);

            \draw[very thick] (2,5) -- (10,5);

        \end{tikzpicture}
        \caption
        {A non-slicible rectangulation with
            two highlighted windmills, sharing one room.
            Its channel graph contains two
            cycles (not shown).}
        \label{fig:windmill}
 \end{minipage}
\end{figure}

\section{Acyclic grid graphs and channel resolutions}
\label{sec:recognizabilityAcyclicGridGraphs}

We establish two graph-theoretic tools used in the
main construction: the recognizability of acyclic
grid digraphs and a characterization of slicible
rectangulations by means of resolved channel graphs.
    For the first result, previously addressed
    in~\cite{DBLP:conf/lata/BorchertR07}, we give
    an independent proof using planar duality and
    locally checkable decorations, inspired
    by~\cite{KenyonProppWilson2000}.
    (Note that acyclicity is not recognizable
    for picture encodings of directed graphs
    allowing edge crossings~\cite{Kari2001}.)
    The second result extends the slicing theorem
    of~\cite{DBLP:reference/crc/Sur-Kolay08}
    to rectangulations with four-way junctions.

\subsection{Acyclic orientations and decorations}
We  establish an acyclicity condition for grid digraphs, obtained by orienting every edge of a rectangular grid (see Figure~\ref{fig:cycle-counting} for an example). The proof uses elementary properties of planar graphs, together with a locally checkable certificate for acyclicity.

We recall some standard graph-theoretic notions.

    \begin{itemize}
        \item For integers $m,n\geq 1$, the \emph{rectangular grid graph} $Q_{m,n}$ has vertex set $[m]\times[n]$, with an edge between two vertices if their coordinates differ by one in exactly one position.

\item A graph is \emph{planar} if it can be drawn in the plane without edge crossings. A \emph{plane graph} is a planar graph with a fixed such drawing. Its \emph{faces} are the connected regions of the plane not occupied by the graph. One face is unbounded, denoted by $f_\infty$; the others
are \emph{bounded}. In the standard embedding of $Q_{m,n}$, the bounded faces are the elementary \emph{unit squares}.

\item A \emph{plane digraph} is a directed graph with a fixed plane embedding. Its \emph{directed dual} $D^*$ has one vertex for each face of $D$, including $f_\infty$, and one arc crossing each arc of $D$, directed from its left face to its right face.

\item A digraph is \emph{strongly connected} if every vertex is reachable from every other vertex by a directed path. By planar directed duality \cite{BangJensenGutin2009}, a connected plane digraph $D$ is acyclic if and only if $D^*$ is strongly connected.

\item Let $V$, $E$, and $F$ be the sets of vertices, edges, and bounded faces of a connected plane graph. Since the unbounded face is excluded, Euler's formula gives \[ |V|-|E|+|F|=1 \, .\]
    \end{itemize}
The next development is based on~\cite{KenyonProppWilson2000}.
Let $Q_{m,n}=(V,E)$ be the rectangular grid graph defined above, and let $D$ be an orientation of its edges.

In what follows we assume $m,n\geq 2$. The cases $m=1$ or $n=1$ will be treated separately in the proof of Theorem~\ref{thm:grid-dag-rec}.

The graph has $(m-1)(n-1)$ bounded faces, namely the elementary squares of the grid. We fix $v_0=(1,1)$, the upper-left corner, as a distinguished vertex, with the first coordinate denoting the row.

For an edge $e\in E$, its \emph{left face} and \emph{right face} are the faces lying to its left and right, respectively, when traversing $e$ according to its orientation in $D$. Either face may be $f_\infty$.

Let $F$ denote the set of bounded faces. A \emph{left decoration} is a  bijection \[ \lambda:E\longrightarrow (V\setminus\{v_0\})\cup F \] such that, for every edge $e\in E$, $\lambda(e)$ is either an endpoint of $e$ or its left face, provided the latter is bounded.
We say that $e$ is \emph{assigned} to $\lambda(e)$. Thus every edge is assigned to exactly one endpoint or bounded face, and every vertex other than $v_0$, as well as every bounded face, receives exactly one edge. Notice that Euler's formula gives \[ |E|=|V|-1+|F|, \] so the two sets have the same
cardinality.
A \emph{right decoration} is defined symmetrically, using the right face instead of the left face. \footnote{Each decoration can equivalently be viewed as a perfect matching in an auxiliary bipartite plane graph. Its vertex classes are the grid edges and $(V\setminus\{v_0\})\cup F$;
    an edge of the    grid is adjacent to its endpoints and to its bounded left (respectively, right) face, if present.
    This construction is closely related to the planar tree--matching correspondence of Temperley, as formulated by~\cite{KenyonProppWilson2000}.}

The validity of either decoration can be checked locally, since all assignments involve only incident edges, vertices, and faces.

Figure~\ref{fig:decorations} illustrates the two
decorations on a simple example, while
Figure~\ref{fig:cycle-counting} shows why a clockwise
directed cycle prevents a left decoration.

\begin{figure}[t]
    \centering
    \begin{minipage}[t]{0.49\linewidth}
        \centering
        \resizebox{\linewidth}{!}{
            \begin{tikzpicture}[x=1cm,y=1cm]
                \begin{scope}[shift={(0,0)}]
                    \basicsquare\cyclearrows
                    \draw[cyclepink,line width=1.5pt]
                    (.88,.88)--(1.12,1.12)
                    (.88,1.12)--(1.12,.88);
                    \node[font=\bfseries\large,
                    align=center,anchor=north]
                    at (1,-.55)
                    {(a) Directed\\four-cycle};
                    \node[font=\normalsize,
                    text=cyclepink,
                    align=center,anchor=north]
                    at (1,-1.75)
                    {No left decoration};
                \end{scope}

                \begin{scope}[shift={(3.5,0)}]
                    \basicsquare\acyclicarrows
                    \commonvertexmatches

                    \fill[faceOrange] (1,2) circle (.055);
                    \draw[fassign] (1,1.92)--(1,1.21);

                    \fill[vertexBlue] (2,1) circle (.048);
                    \draw[vassign]
                    (2.04,1) ..
                    controls (2.35,1.12)
                    and (2.35,1.77) ..
                    (2.04,1.94);

                    \node[font=\bfseries\large,
                    align=center,anchor=north]
                    at (1,-.55)
                    {(b) Left\\decoration};
                    \node[font=\normalsize,
                    align=center,anchor=north]
                    at (1,-1.75)
                    {Top edge $\to f$};
                \end{scope}

                \begin{scope}[shift={(7,0)}]
                    \basicsquare\acyclicarrows
                    \commonvertexmatches

                    \fill[faceOrange] (2,1) circle (.055);
                    \draw[fassign] (1.91,1)--(1.22,1);

                    \fill[vertexBlue] (1,2) circle (.048);
                    \draw[vassign]
                    (1,2.04) ..
                    controls (1.15,2.33)
                    and (1.79,2.33) ..
                    (1.94,2.05);

                    \node[font=\bfseries\large,
                    align=center,anchor=north]
                    at (1,-.55)
                    {(c) Right\\decoration};
                    \node[font=\normalsize,
                    align=center,anchor=north]
                    at (1,-1.75)
                    {Right edge $\to f$};
                \end{scope}

            \end{tikzpicture}
        }
            \caption{A directed four-cycle and its decorations.
                (a) A clockwise cycle prevents a left decoration.
                (b,c) Reversing the upper arc yields an acyclic
                orientation admitting both left and right
                decorations. Dotted blue and dashed orange
                connections indicate assignments to vertices
                and faces, respectively.}
        \label{fig:decorations}
    \end{minipage}
    \hfill
    \begin{minipage}[t]{0.49\linewidth}
        \centering
        \resizebox{\linewidth}{!}{
            \begin{tikzpicture}[x=1.08cm,y=1.08cm]

                \foreach \i in {0,1,2}{
                    \foreach \j in {0,1,2}{
                        \fill[white!6]
                        (\i,\j) rectangle ++(1,1);
                    }
                }

                \foreach \i in {1,2}{
                    \draw[insideTeal,line width=1.75pt]
                    (\i,0)--(\i,3);
                    \draw[insideTeal,line width=1.75pt]
                    (0,\i)--(3,\i);
                }

                \draw[cycleRed,line width=2.25pt]
                (0,0) rectangle (3,3);

                \foreach \i in {0,1,2}{
                    \pgfmathsetmacro{\lo}{\i+0.31}
                    \pgfmathsetmacro{\hi}{\i+0.69}

                    \draw[
                    cycleRed,
                    -{Stealth[length=2.45mm,width=1.8mm]},
                    line width=1.65pt
                    ] (\lo,3)--(\hi,3);

                    \draw[
                    cycleRed,
                    -{Stealth[length=2.45mm,width=1.8mm]},
                    line width=1.65pt
                    ] (3,\hi)--(3,\lo);

                    \draw[
                    cycleRed,
                    -{Stealth[length=2.45mm,width=1.8mm]},
                    line width=1.65pt
                    ] (\hi,0)--(\lo,0);

                    \draw[
                    cycleRed,
                    -{Stealth[length=2.45mm,width=1.8mm]},
                    line width=1.65pt
                    ] (0,\lo)--(0,\hi);
                }

                \foreach \i in {0,1,2}{
                    \foreach \j in {0,1,2}{
                        \fill[faceOrange!88]
                        (\i+0.5,\j+0.5)
                        circle (0.082);
                    }
                }

                \foreach \i in {0,1,2,3}{
                    \foreach \j in {0,1,2,3}{
                        \filldraw[
                        fill=white,
                        draw=ink!65,
                        line width=.65pt
                        ] (\i,\j) circle (.055);
                    }
                }

                \foreach \i in {1,2}{
                    \foreach \j in {1,2}{
                        \filldraw[
                        fill=vertexBlue,
                        draw=white,
                        line width=.6pt
                        ] (\i,\j) circle (.105);
                    }
                }

                \node[
                font=\normalsize\bfseries,
                text=ink,
                align=center
                ] at (1.5,-.52)
                {Clockwise directed cycle $C$};

                \begin{scope}[shift={(4.0,2.96)}]
                    \node[
                    anchor=north west,
                    text=ink,
                    font=\normalsize\bfseries
                    ] at (0,0)
                    {Interior recipients};

                    \fill[vertexBlue]
                    (.11,-.62) circle (.095);
                    \node[
                    anchor=west,
                    font=\normalsize,
                    text=ink
                    ] at (.34,-.62)
                    {$v=4$ interior vertices};

                    \fill[faceOrange!88]
                    (.11,-1.17) circle (.075);
                    \node[
                    anchor=west,
                    font=\normalsize,
                    text=ink
                    ] at (.34,-1.17)
                    {$f=9$ enclosed faces};

                    \draw[insideTeal,line width=2pt]
                    (-.02,-1.72)--(.25,-1.72);
                    \node[
                    anchor=west,
                    font=\normalsize,
                    text=ink
                    ] at (.34,-1.72)
                    {$e=12$ available edges};

                    \draw[ink!25,line width=.55pt]
                    (0,-2.07)--(3.6,-2.07);

                    \node[
                    anchor=north west,
                    font=\Large,
                    text=ink
                    ] at (0,-2.25)
                    {$v+f=13>12=e$};

                \end{scope}

            \end{tikzpicture}
        }

 \caption{The counting obstruction to a left
     decoration for a clockwise directed cycle $C$.
     The number of interior recipients exceeds
     the number of available edges by one,
     as follows from Euler's formula $v+f=e+1$,
     since no edge of $C$ can serve an interior recipient.}
        \label{fig:cycle-counting}
    \end{minipage}

\end{figure}

\begin{lemma}\label{lem:grid-decorations}
	An orientation $D$ of $Q_{m,n}$ is acyclic if and only if
	it admits both a left decoration and a right decoration.
\end{lemma}

\begin{proof}
	We first prove that an acyclic orientation admits both decorations.

Suppose that $D$ is acyclic. By planar duality, $D^*$ is strongly connected. Choose a spanning tree $T^*$ of $D^*$ directed towards $f_\infty$, for example by choosing at each bounded face the first arc of a shortest path to $f_\infty$.

For each bounded face, assign to it the primal edge corresponding to its unique outgoing arc in $T^*$. These assignments satisfy the left-face condition.

Let $T$ be the spanning subgraph of the undirected grid consisting of the edges whose dual arcs do not belong to $T^*$. By Euler's formula, $T$ has $|V|-1$ edges.
Moreover, $T$ cannot contain a cycle, since such a cycle would separate some bounded face from $f_\infty$ in $T^*$.
Hence $T$ is a spanning tree.
Root $T$ at $v_0$ and assign each of its edges to its endpoint farther from $v_0$.
Together, the two assignments form a left decoration of $D$.
Applying the same construction to the orientation obtained by reversing all arcs of $D$ yields a right decoration.

	\par
	We now prove the converse. Suppose that $D$ contains a directed cycle $C$. We may assume that $C$ is simple.

First suppose that $C$ is oriented clockwise. For every arc of $C$, the face incident with that arc on the interior side of $C$ lies to its right. Therefore, no arc of $C$ can be assigned to an enclosed face in a left decoration.

Let $v$ be the number of grid vertices strictly inside $C$, let $f$ be the number of elementary square faces enclosed by $C$, and let $e$ be the number of grid edges contained in the region bounded by $C$, excluding the edges of $C$ itself. Let $k$ be the number of vertices of $C$, which is also
the number of its arcs.

Applying Euler's formula to the connected plane graph consisting of $C$ and all grid vertices and edges in its interior gives
\( (v+k)-(e+k)+(f+1)=2, \)
where the additional face is the unbounded one. Hence
\( v-e+f=1. \)

The distinguished vertex $v_0$ lies on the outer boundary of the rectangular grid, so it cannot lie strictly inside $C$.

In a left decoration, each of the $v$ strictly interior vertices and each of the $f$ enclosed faces must receive a different edge. No edge of $C$ can be assigned to these interior recipients: its endpoints lie on $C$, and the left-face condition excludes its assignment to an enclosed face.
Hence these $v+f$ recipients must receive distinct edges among the $e$ edges inside $C$ but not belonging to $C$. However, Euler's formula gives
\( v+f=e+1, \)
a contradiction.
Thus a clockwise directed cycle excludes a left decoration. See Figure~\ref{fig:cycle-counting} for an example.

If $C$ is oriented counterclockwise, the symmetric argument excludes a right decoration. Therefore a graph admitting both decorations contains
	no directed cycle.
\end{proof}

We use the following elementary property of
acyclic directed subgraphs.
\begin{proposition}\label{prop:acyclic-completion}
	Let $G=(V,E)$ be a finite undirected graph,
	and let $D$ be an orientation of a subgraph
	of $G$.
	Then $D$ is acyclic if and only if its
	orientations can be extended to an acyclic
	orientation of $G$.
\end{proposition}

\begin{proof}
	The backward implication is immediate, since taking a subgraph cannot create directed cycles.

Conversely, suppose that $D$ is acyclic. Extend its vertex set to $V$ by adding isolated vertices, and choose a topological ordering of $V$. Orient every remaining edge of $G$ from its earlier endpoint to its later endpoint. Every arc of the resulting orientation follows the same linear ordering,
so the orientation is acyclic.
\end{proof}

We establish a recognizability result for directed grid graphs encoded by pictures:
the vertices are the pixels, the
arcs connect horizontally or vertically adjacent pixels, and we  allow some grid edges to be missing.

We follow the notation for edges and arcs of~\cite{DBLP:conf/lata/BorchertR07}.
The alphabet for directed grid graphs is
\begin{equation}\label{eq:Delta_ReinhartGridAlphabet}
\Delta=\{-1,0,1\}^4.
\end{equation}
Each symbol is a quadruple $(\ell,r,u,d)$ whose components describe the connections
of a pixel to its left, right, upper and lower neighbors: a component is $0$ if the
corresponding arc is absent, $1$ for an outgoing arc, and $-1$ for an incoming arc.
Abbreviations for the labels used in Section~\ref{sec:main_results}, with their
graphical representations, are listed in Table~\ref{tab:directed-labels}
(Appendix~\ref{app:tables}).

A picture over $\Delta$ encodes a directed grid graph when the labels of adjacent pixels are consistent: if $(\ell,r,u,d)$ and $(\ell',r',u',d')$ are horizontally adjacent, in this order, then $r=-\ell'$; if they are vertically adjacent, with the first above the second, then $d=-u'$.
Moreover,
components corresponding to arcs outside the picture boundary must be zero.
For example, a pixel labeled $(1,1,0,0)$ has two outgoing horizontal  arcs, so its left neighbor must have a label of the form $(\ast,-1,\ast,\ast)$, and its right neighbor one of the form $(-1,\ast,\ast,\ast)$.

For instance, the picture
\(
\begin{pmatrix}
	(0,-1,0,0) & (1,1,0,0) & (-1,0,0,0)
\end{pmatrix}
\)
encodes a directed path with two arcs
pointing away from its central vertex:
\(
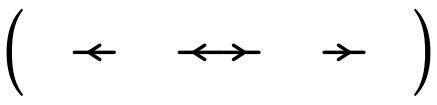
\begin{pmatrix}
	\DD{0}{-1}{0}{0} & \DD{1}{1}{0}{0} & \DD{-1}{0}{0}{0}
\end{pmatrix}.
\)

The picture
\(
\begin{pmatrix}
	(0,1,0,-1) & (-1,0,0,1)\\
	(0,-1,1,0) & (1,0,-1,0)
\end{pmatrix}
\)
encodes a directed cycle of length four:
\(
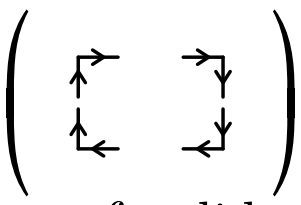
\begin{pmatrix}
	\DD{0}{1}{0}{-1} & \DD{-1}{0}{0}{1} \\
	\DD{0}{-1}{1}{0} & \DD{1}{0}{-1}{0}
\end{pmatrix}.
\)

We call such pictures \emph{valid graph encodings}.
Let $L_{\mathrm{dag}}$ denote the language of
valid encodings of acyclic directed grid graphs.

\subsection{Recognizability of acyclic grid graphs}
\label{ssec:acyclic_grid_graphs_recognizable}

We use the preceding characterization of
acyclic orientations to recognize their
encodings as grid digraphs.

\begin{theorem}\label{thm:grid-dag-rec}
	The language $L_{\mathrm{dag}}$ belongs to
	\REC.
\end{theorem}

\begin{proof}
	From Proposition~\ref{prop:acyclic-completion}, a directed grid graph is acyclic if and only if its missing edges can be oriented so as to obtain an acyclic orientation of the complete rectangular grid.

We can therefore nondeterministically orient the missing edges, checking locally that the resulting orientation preserves all arcs already present. It remains to show that the acyclic orientations of the complete rectangular grid form a recognizable language.

By Lemma~\ref{lem:grid-decorations}, such an orientation is acyclic if and only if it admits both a left decoration and a right decoration. We claim that the existence of these objects is a recognizable condition.

Indeed, the completed orientation and both decorations can be guessed by enriching each pixel with symbols from a finite auxiliary alphabet. The correctness of the guesses requires only the following checks.
The original graph encoding is consistent, each original arc retains its prescribed direction, and every missing edge receives exactly one direction; the choices made at the  ends of an edge agree.

For each decoration, every edge is assigned exactly once, either to one endpoint or to an adjacent bounded face. Every vertex except the upper-left corner receives exactly one edge, and every elementary square face receives exactly one edge. The upper-left corner receives none.

Finally, whenever an edge is assigned to a face, that face must lie on the prescribed side of the oriented edge.

All these checks involve neighborhoods of bounded size: an edge and its endpoints, the edges incident on one vertex, or the four edges surrounding one elementary square. The external border identifies the distinguished corner and the bounded faces.
These conditions can be enforced by $2\times2$ tiles using a finite enrichment of the auxiliary alphabet. Projecting away the auxiliary information gives exactly $L_{\mathrm{dag}}$.
Since \REC\ consists of projections of local picture languages, we conclude that
	\(
	L_{\mathrm{dag}}\in\mathrm{REC}.
	\)

	If the grid has only one row or one column,
	its underlying graph is a path and every
	orientation is acyclic. These cases are
	recognizable by the ordinary local consistency
	conditions and do not affect the result.
	\end{proof}

\subsection{Resolutions and channel graphs}
\label{subsec:resolutions}

We extend the notion of channel graph to
rectangulations with four-way junctions,
by resolving each such junction into two
virtual T-junctions.

\begin{definition}[Resolution and channel graph]
	\label{def:resolution}
	Let $P$ be a rectangulation, possibly
	containing four-way junctions.
	A \emph{resolution} $\sigma$ of $P$ chooses
	at each four-way junction either horizontal
	or vertical continuation. The chosen wall
	continues through the junction, while the
	two opposite branches of the orthogonal
	wall terminate there, forming the bases of two \emph{virtual}
	T-junctions.

	The \emph{channels determined by $\sigma$}
	are the maximal (straight) internal wall
	segments under these continuation rules.
	Walls on the external contour are excluded.

	The \emph{channel graph} $G_{\mathrm{ch}}(P,\sigma)$
	has these channels as vertices, with an
	arc from the crosspiece to the base at
	each ordinary or virtual T-junction.
	Junctions on the external contour
	contribute no arcs.
\end{definition}
A resolution changes only the decomposition into channels, not the underlying rectangulation.

\begin{theorem}
    \label{theor:general-channel-graph}
    A rectangulation $P$ is slicible if, and only if, there exists a resolution $\sigma$ of its four-way junctions such that $G_{\mathrm{ch}}(P,\sigma)$ is acyclic.
\end{theorem}

\begin{proof}
	We prove both implications by induction on the number of rooms. The case of a single room is immediate, since its channel graph is empty.
\par
Suppose first that $P$ is slicible. Let $c$ be the first cut of a slicible decomposition, dividing $P$ into two smaller rectangulations $P_1$ and $P_2$.

By induction, there exist resolutions $\sigma_1$ and $\sigma_2$ of $P_1$ and $P_2$ whose channel graphs are acyclic. We combine these resolutions into a resolution $\sigma$ of $P$ by choosing continuation along $c$ at every four-way junction lying on $c$. Thus $c$ remains a single channel, while
orthogonal channels terminate at it.
Every channel other than $c$ belongs to exactly one of the two subrectangulations. Hence $G_{\mathrm{ch}}(P,\sigma)$ consists of the two acyclic channel graphs, together with the vertex $c$ and arcs from $c$ to channels terminating on it. There are no arcs between channels of different
subrectangulations, and $c$ has no incoming arcs. Therefore $G_{\mathrm{ch}}(P,\sigma)$ is acyclic.
\par
Conversely, suppose that a resolution $\sigma$ makes $G_{\mathrm{ch}}(P,\sigma)$ acyclic.

If $P$ has more than one room, its channel graph is nonempty and, being acyclic, has a vertex $c$ of indegree zero.
The corresponding channel cannot terminate at an internal junction, since every terminating channel is the base of an ordinary or virtual T-junction and therefore receives an incoming arc.
Hence both endpoints of $c$ lie on the external boundary of $P$. Since $c$ is an internal wall segment, it joins two opposite sides of the rectangle and determines a slicible cut.
Cutting along $c$ produces two smaller rectangulations $P_1$ and $P_2$.

As in the forward implication, every channel other than $c$ belongs to exactly one subrectangulation. Their channel graphs, under the resolutions induced by $\sigma$, are obtained by deleting $c$ and its incident arcs, and are therefore acyclic.

By induction, both $P_1$ and $P_2$ are slicible. Performing the cut along $c$ first, followed by their slicible decompositions, proves that $P$ is slicible.
\end{proof}

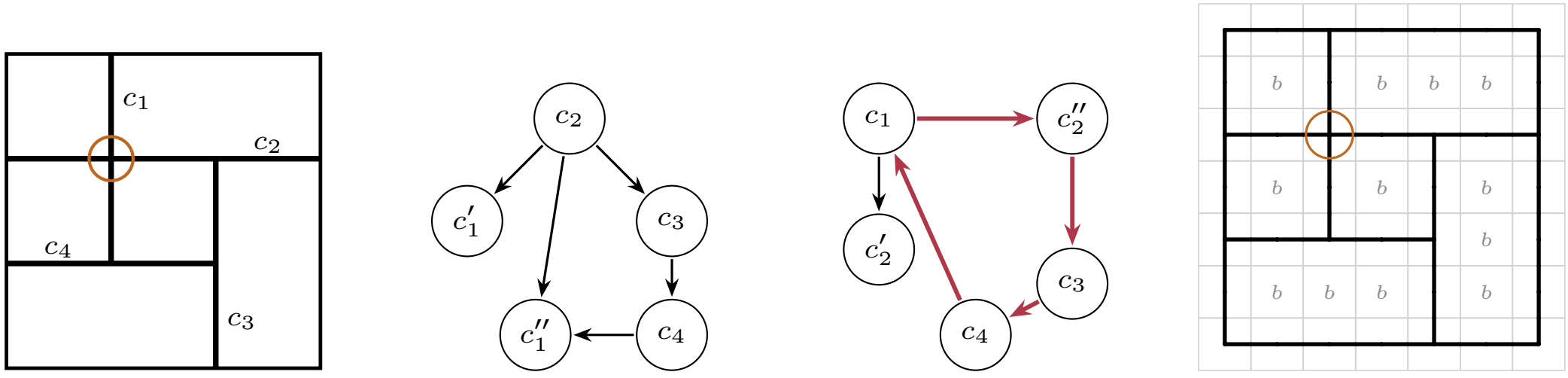
\providecolor{runRed}{RGB}{176,55,71}
\providecolor{runBlue}{RGB}{30,100,185}
\providecolor{runJ}{RGB}{190,103,31}
\begin{figure}[t]
    \centering
    \tikzset{
        rwall/.style={line width=.9pt},
        rchan/.style={line width=1.4pt},
        cname/.style={font=\scriptsize,fill=white,inner sep=.6pt},
        gnode/.style={draw,circle,minimum size=6.2mm,inner sep=0pt,font=\scriptsize,fill=white},
        garc/.style={-{Stealth[length=1.6mm]},line width=.6pt,shorten >=.5pt,shorten <=.5pt},
        gcyc/.style={-{Stealth[length=1.9mm]},line width=1.1pt,draw=runRed,shorten >=.5pt,shorten <=.5pt},
    }
    \begin{minipage}[b]{0.235\linewidth}
        \centering
        \begin{tikzpicture}[x=4.6mm,y=4.6mm]
            \draw[rwall] (0,0) rectangle (6,-6);
            \draw[rchan] (2,0) -- (2,-4);      
            \draw[rchan] (0,-2) -- (6,-2);     
            \draw[rchan] (4,-2) -- (4,-6);     
            \draw[rchan] (0,-4) -- (4,-4);     
            \draw[runJ,line width=.8pt] (2,-2) circle (.42);
            \node[cname,anchor=west] at (2.15,-.9) {$c_1$};
            \node[cname,anchor=south] at (5,-1.95) {$c_2$};
            \node[cname,anchor=west] at (4.15,-5.1) {$c_3$};
            \node[cname,anchor=south] at (1,-3.95) {$c_4$};
        \end{tikzpicture}
        \subcaption{Rectangulation}\label{fig:run-rect}
    \end{minipage}\hfill
    \begin{minipage}[b]{0.235\linewidth}
        \centering
        \begin{tikzpicture}[x=1cm,y=1cm]
            \node[gnode] (c2)  at (0.9,1.9) {$c_2$};
            \node[gnode] (c1a) at (0,1.0)   {$c_1'$};
            \node[gnode] (c3)  at (1.8,1.0) {$c_3$};
            \node[gnode] (c4)  at (1.8,0)   {$c_4$};
            \node[gnode] (c1b) at (0.6,0)   {$c_1''$};
            \draw[garc] (c2) -- (c1a);
            \draw[garc] (c2) -- (c3);
            \draw[garc] (c2) -- (c1b);
            \draw[garc] (c3) -- (c4);
            \draw[garc] (c4) -- (c1b);
        \end{tikzpicture}
        \subcaption{Horizontal resolution}\label{fig:run-gh}
    \end{minipage}\hfill
    \begin{minipage}[b]{0.235\linewidth}
        \centering
        \begin{tikzpicture}[x=1cm,y=1cm]
            \node[gnode] (c1)  at (0,1.9)   {$c_1$};
            \node[gnode] (c2a) at (0,0.75)  {$c_2'$};
            \node[gnode] (c2b) at (1.7,1.9) {$c_2''$};
            \node[gnode] (c3)  at (1.7,0.45){$c_3$};
            \node[gnode] (c4)  at (0.85,0)  {$c_4$};
            \draw[garc] (c1) -- (c2a);
            \draw[gcyc] (c1) -- (c2b);
            \draw[gcyc] (c2b) -- (c3);
            \draw[gcyc] (c3) -- (c4);
            \draw[gcyc] (c4) -- (c1);
        \end{tikzpicture}
        \subcaption{Vertical resolution}\label{fig:run-gv}
    \end{minipage}\hfill
    \begin{minipage}[b]{0.235\linewidth}
        \centering
        \begin{tikzpicture}[x=4.6mm,y=4.6mm]
            \foreach \i in {0,...,6}{\foreach \j in {0,...,6}{\draw[black!18,line width=.3pt] (\j-.5,-\i-.5) rectangle (\j+.5,-\i+.5);}}
            \draw[line width=1pt,line cap=round] (0,0) -- (0+.5,0) (0,0) -- (0,0-.5);
            \draw[line width=1pt,line cap=round] (1,0) -- (1-.5,0) (1,0) -- (1+.5,0);
            \draw[line width=1pt,line cap=round] (2,0) -- (2-.5,0) (2,0) -- (2+.5,0) (2,0) -- (2,0-.5);
            \draw[line width=1pt,line cap=round] (3,0) -- (3-.5,0) (3,0) -- (3+.5,0);
            \draw[line width=1pt,line cap=round] (4,0) -- (4-.5,0) (4,0) -- (4+.5,0);
            \draw[line width=1pt,line cap=round] (5,0) -- (5-.5,0) (5,0) -- (5+.5,0);
            \draw[line width=1pt,line cap=round] (6,0) -- (6-.5,0) (6,0) -- (6,0-.5);
            \draw[line width=1pt,line cap=round] (0,-1) -- (0,-1+.5) (0,-1) -- (0,-1-.5);
            \node[font=\tiny,text=black!45] at (1,-1) {$b$};
            \draw[line width=1pt,line cap=round] (2,-1) -- (2,-1+.5) (2,-1) -- (2,-1-.5);
            \node[font=\tiny,text=black!45] at (3,-1) {$b$};
            \node[font=\tiny,text=black!45] at (4,-1) {$b$};
            \node[font=\tiny,text=black!45] at (5,-1) {$b$};
            \draw[line width=1pt,line cap=round] (6,-1) -- (6,-1+.5) (6,-1) -- (6,-1-.5);
            \draw[line width=1pt,line cap=round] (0,-2) -- (0+.5,-2) (0,-2) -- (0,-2+.5) (0,-2) -- (0,-2-.5);
            \draw[line width=1pt,line cap=round] (1,-2) -- (1-.5,-2) (1,-2) -- (1+.5,-2);
            \draw[line width=1pt,line cap=round] (2,-2) -- (2-.5,-2) (2,-2) -- (2+.5,-2) (2,-2) -- (2,-2+.5) (2,-2) -- (2,-2-.5);
            \draw[line width=1pt,line cap=round] (3,-2) -- (3-.5,-2) (3,-2) -- (3+.5,-2);
            \draw[line width=1pt,line cap=round] (4,-2) -- (4-.5,-2) (4,-2) -- (4+.5,-2) (4,-2) -- (4,-2-.5);
            \draw[line width=1pt,line cap=round] (5,-2) -- (5-.5,-2) (5,-2) -- (5+.5,-2);
            \draw[line width=1pt,line cap=round] (6,-2) -- (6-.5,-2) (6,-2) -- (6,-2+.5) (6,-2) -- (6,-2-.5);
            \draw[line width=1pt,line cap=round] (0,-3) -- (0,-3+.5) (0,-3) -- (0,-3-.5);
            \node[font=\tiny,text=black!45] at (1,-3) {$b$};
            \draw[line width=1pt,line cap=round] (2,-3) -- (2,-3+.5) (2,-3) -- (2,-3-.5);
            \node[font=\tiny,text=black!45] at (3,-3) {$b$};
            \draw[line width=1pt,line cap=round] (4,-3) -- (4,-3+.5) (4,-3) -- (4,-3-.5);
            \node[font=\tiny,text=black!45] at (5,-3) {$b$};
            \draw[line width=1pt,line cap=round] (6,-3) -- (6,-3+.5) (6,-3) -- (6,-3-.5);
            \draw[line width=1pt,line cap=round] (0,-4) -- (0+.5,-4) (0,-4) -- (0,-4+.5) (0,-4) -- (0,-4-.5);
            \draw[line width=1pt,line cap=round] (1,-4) -- (1-.5,-4) (1,-4) -- (1+.5,-4);
            \draw[line width=1pt,line cap=round] (2,-4) -- (2-.5,-4) (2,-4) -- (2+.5,-4) (2,-4) -- (2,-4+.5);
            \draw[line width=1pt,line cap=round] (3,-4) -- (3-.5,-4) (3,-4) -- (3+.5,-4);
            \draw[line width=1pt,line cap=round] (4,-4) -- (4-.5,-4) (4,-4) -- (4,-4+.5) (4,-4) -- (4,-4-.5);
            \node[font=\tiny,text=black!45] at (5,-4) {$b$};
            \draw[line width=1pt,line cap=round] (6,-4) -- (6,-4+.5) (6,-4) -- (6,-4-.5);
            \draw[line width=1pt,line cap=round] (0,-5) -- (0,-5+.5) (0,-5) -- (0,-5-.5);
            \node[font=\tiny,text=black!45] at (1,-5) {$b$};
            \node[font=\tiny,text=black!45] at (2,-5) {$b$};
            \node[font=\tiny,text=black!45] at (3,-5) {$b$};
            \draw[line width=1pt,line cap=round] (4,-5) -- (4,-5+.5) (4,-5) -- (4,-5-.5);
            \node[font=\tiny,text=black!45] at (5,-5) {$b$};
            \draw[line width=1pt,line cap=round] (6,-5) -- (6,-5+.5) (6,-5) -- (6,-5-.5);
            \draw[line width=1pt,line cap=round] (0,-6) -- (0+.5,-6) (0,-6) -- (0,-6+.5);
            \draw[line width=1pt,line cap=round] (1,-6) -- (1-.5,-6) (1,-6) -- (1+.5,-6);
            \draw[line width=1pt,line cap=round] (2,-6) -- (2-.5,-6) (2,-6) -- (2+.5,-6);
            \draw[line width=1pt,line cap=round] (3,-6) -- (3-.5,-6) (3,-6) -- (3+.5,-6);
            \draw[line width=1pt,line cap=round] (4,-6) -- (4-.5,-6) (4,-6) -- (4+.5,-6) (4,-6) -- (4,-6+.5);
            \draw[line width=1pt,line cap=round] (5,-6) -- (5-.5,-6) (5,-6) -- (5+.5,-6);
            \draw[line width=1pt,line cap=round] (6,-6) -- (6-.5,-6) (6,-6) -- (6,-6+.5);
            \draw[runJ,line width=.6pt] (2,-2) circle (.45);
        \end{tikzpicture}
        \subcaption{Thin-wall picture}\label{fig:run-thin}
    \end{minipage}
    \caption{Running example. (a)~A slicible rectangulation (first cut along
        $c_2$) with one four-way junction, circled.
        (b)~Channel graph for horizontal continuation at the junction:
        $c_1$ splits into $c_1'$ and $c_1''$, and the graph is acyclic.
        (c)~Channel graph for vertical continuation: $c_2$ splits into
        $c_2'$ and $c_2''$, and the cycle
        $c_1\to c_2''\to c_3\to c_4\to c_1$ appears.
        Hence the choice of resolution matters
        (Theorem~\ref{theor:general-channel-graph}).
        (d)~The corresponding $7\times7$ thin-wall floorplan picture.}
    \label{fig:running}
\end{figure}

\section{Thin-wall representations of rectangulations}\label{sec:thinRepresentation}

We encode rectangulations, including those with four-way junctions, as thin-wall pictures, in which each wall occupies one row or one column. We then give local conditions characterizing the valid encodings; for simplicity, we assume that every room has a nonempty interior. This is no restriction for our purposes (see Lemma~\ref{lem:double-thin}).

The alphabet $\Sigma$ of thin-wall pictures consists of four-bit symbols:
\begin{equation}\label{eq:thinAlphabet}
    \Sigma
    =
    \{(0,0,0,0)\}\;
    \cup \;
    \bigl\{
    (\ell,r,u,d)\in\{0,1\}^4 \, : \,
    \ell+r+u+d\in\{2,3,4\}
    \bigr\}.
\end{equation}
Notice the inclusion $\Sigma\subsetneq\Delta$, where $\Delta$ is the grid alphabet of  formula ~\eqref{eq:Delta_ReinhartGridAlphabet} (detailed in Table~\ref{tab:directed-labels} of Appendix A),
 but the components $\ell,r,u,d$ now represent undirected wall connections to the left, right, above, and below the pixel, respectively.

The all-zero symbol represents a blank pixel in the interior of a room. Symbols with exactly one nonzero component are excluded,
since in a rectangulation the end of wall may not be dangling.
The symbols in $\Sigma \setminus  \{(0,0,0,0)\}$ represent straight wall segments, corners, T-junctions, and four-way junctions. For
example, $(1,1,0,1)$ represents a T-junction where a horizontal wall continues straight and a vertical wall terminates at it from below.

We use the following abbreviations: $b=(0,0,0,0)$ is the blank, $H$ and $V$ are the straight walls, $C_{NW},C_{NE},C_{SW},C_{SE}$ the corners, $T_N=(1,1,0,1)$, $T_S$, $T_E=(1,0,1,1)$, $T_W$ the T-junctions (named after the side of the contour on which they may lie), and $J_4$ the four-way junction. Table~\ref{tab:thin-wall-symbols} in Appendix~\ref{app:tables} lists all the symbols with their graphical representations.

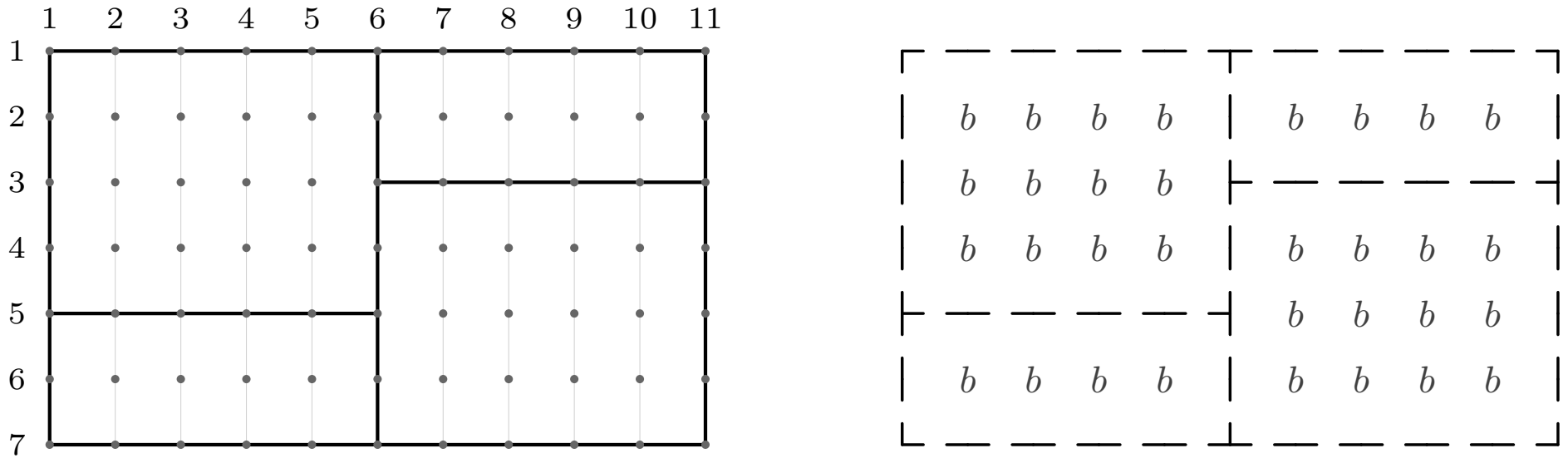
\begin{figure}[t]
    \centering
    \begin{tikzpicture}[scale=0.9,x=0.58cm,y=-0.58cm]

        \begin{scope}

            \draw[step=1,gray!35,very thin]
            (1,1) grid (11,7);

            \draw[thick] (1,1) rectangle (11,7);

            \draw[thick] (6,1) -- (6,7);
            \draw[thick] (6,3) -- (11,3);
            \draw[thick] (1,5) -- (6,5);

            \foreach \r in {1,...,7}{
                \foreach \c in {1,...,11}{
                    \fill[black!60] (\c,\r)
                    circle[radius=1.05pt];
                }
            }

            \foreach \c in {1,...,11}{
                \node[font=\scriptsize]
                at (\c,0.5) {$\c$};
            }
            \foreach \r in {1,...,7}{
                \node[font=\scriptsize]
                at (0.5,\r) {$\r$};
            }

            \node[font=\scriptsize] at (6,8)
            {(a) Integer-grid rectangulation};

        \end{scope}

        \begin{scope}[shift={(13,0)}]

            \def\thinpix#1#2#3{
                \node[inner sep=0pt] at (#1,#2) {#3};
            }

            \foreach \r in {2,4,6}{
                \foreach \c in {2,3,4,5,7,8,9,10}{
                    \thinpix{\c}{\r}
                    {{\footnotesize\color{black!75}$b$}}
                }
            }
            \foreach \c in {2,3,4,5}{
                \thinpix{\c}{3}
                {{\footnotesize\color{black!75}$b$}}
            }
            \foreach \c in {7,8,9,10}{
                \thinpix{\c}{5}
                {{\footnotesize\color{black!75}$b$}}
            }

            \foreach \c in {2,3,4,5,7,8,9,10}{
                \thinpix{\c}{1}{\WallH}
                \thinpix{\c}{7}{\WallH}
            }

            \foreach \r in {2,4,6}{
                \foreach \c in {1,6,11}{
                    \thinpix{\c}{\r}{\WallV}
                }
            }
            \thinpix{1}{3}{\WallV}
            \thinpix{11}{5}{\WallV}

            \foreach \c in {7,8,9,10}{
                \thinpix{\c}{3}{\WallH}
            }
            \foreach \c in {2,3,4,5}{
                \thinpix{\c}{5}{\WallH}
            }

            \thinpix{1}{1}{\CNW}
            \thinpix{11}{1}{\CNE}
            \thinpix{1}{7}{\CSW}
            \thinpix{11}{7}{\CSE}

            \thinpix{6}{1}{\TN}
            \thinpix{6}{7}{\TS}
            \thinpix{6}{3}{\TW}
            \thinpix{11}{3}{\TE}
            \thinpix{1}{5}{\TW}
            \thinpix{6}{5}{\TE}

            \node[font=\scriptsize] at (6,8)
            {(b) Graphical representation};

        \end{scope}

    \end{tikzpicture}

    \caption{An integer-grid rectangulation and its
        thin-wall floorplan picture:
        (a) rectangulation of $[1,11]\times[1,7]$;
        (b) graphical representation of the
        corresponding $7\times11$ picture. In (b), wall segments are drawn slightly shorter
        than the pixel size to make individual pixels
        distinguishable.}
    \label{fig:thin-floorplan-example}
    \end{figure}

For integers $a,b\geq1$, an \emph{integer-grid rectangulation} of $[1,a]\times[1,b]$ is a partition of this rectangle into axis-aligned rectangles whose vertices have integer coordinates. Four-way junctions are allowed, so the rectangulation need not be triangulated. In what follows, we consider
only the case in which every room has width and height at least two grid units, and hence contains at least one interior grid point.

{
    We represent integer-grid rectangulations by
\emph{thin floorplan pictures}
as illustrated in
Fig.~\ref{fig:running}(d).
Picture positions are indexed in row--column
order, whereas grid points use Cartesian
coordinates. Thus picture position $(i,j)$
corresponds to grid point $(j,i)$.
The symbol at each picture position specifies
which of the four unit segments incident with
the corresponding grid point belong to walls
of the rectangulation.
Grid points interior to rooms are represented
by blank pixels $b$.
}

For a picture $p\in\Sigma^{m,n}$, write $p(i,j)=(\ell_{i,j},r_{i,j},u_{i,j},d_{i,j})$.
Two horizontally adjacent positions $(i,j),(i,j+1)$ are \emph{joined in $p$}
if $r_{i,j}=\ell_{i,j+1}=1$, and two vertically adjacent positions $(i,j),(i+1,j)$ if
$d_{i,j}=u_{i+1,j}=1$; we then call them a \emph{joined pair}.
We call \emph{cell}  the set of positions $\{i,i+1\}\times\{j,j+1\}$ of a $2\times2$ subpicture;
its \emph{sides} are the four pairs of adjacent positions it contains.
The \emph{contour positions} of picture $p$ are those in its first and last rows and columns.

\begin{definition}[Thin floorplan pictures]
    \label{def:thin-floorplan}
	The language $L_{\mathrm{fp}}$ of \emph{thin floorplan pictures} is the set of
	pictures $p\in\Sigma^{m,n}$, with $m,n\geq 1$, such that:
	\begin{enumerate}
		\item[(a)] wall connections agree: $r_{i,j}=\ell_{i,j+1}$ and
		$d_{i,j}=u_{i+1,j}$ for all adjacent positions;
		\item[(b)] no connection points outside the picture:
		$\ell_{i,1}=r_{i,n}=u_{1,j}=d_{m,j}=0$ for all $i\in[1,m]$ and $j\in[1,n]$;
		\item[(c)] all positions in the first and last rows and columns are nonblank,
		and corner symbols occur exactly at $(1,1)$, $(1,n)$, $(m,1)$, $(m,n)$;
		\item[(d)] any two adjacent nonblank positions are joined;
		\item[(e)] no cell has all four sides joined.
	\end{enumerate}
\end{definition}

These conditions imply that $m,n\geq 3$.

\begin{observation}\label{obs:three-sides}
	In a picture of $L_{\mathrm{fp}}$, no cell has three or more joined sides.
\end{observation}

\begin{proof}
	Four are excluded by (e). If exactly three sides are joined, the two positions of
	the fourth side belong to
	joined pairs, hence are nonblank, so the fourth side is
	joined by (d), a contradiction.
\end{proof}

For instance, no two parallel walls are at distance one; in particular, consecutive
junctions on a wall never branch on the same side, and the
pixels next to the ends of a wall are straight wall pixels.
The language $L_{\mathrm{fp}}$ can also be described by regular expressions for its rows
and columns (Appendix~\ref{app:tables}); this description is not used in the sequel.

\begin{lemma}[Locality and geometric interpretation]
    \label{lem:thin-floorplan-local}
    The language $L_{\mathrm{fp}}$ is local.
    For every $m,n\geq 3$, its pictures
    of size $m\times n$ are in bijection
    with integer-grid rectangulations of
    $[1,n]\times[1,m]$ in which every room
    has width and height at least two
    grid units.
\end{lemma}

\begin{proof}
\emph{Locality.}
Conditions (a), (b) and (d) concern pairs of adjacent positions of $\widehat p$,
condition (c) concerns the positions next to the border $\#$, and (e) concerns
$2\times2$ subpictures. Since every pair of adjacent positions of $\widehat p$ lies in
some $2\times2$ tile of $\widehat p$, all conditions can be checked on the tiles of
$\widehat p$, and $L_{\mathrm{fp}}$ is the local language defined by the tiles
satisfying them.

\emph{Terminology.}
On the geometric side, the \emph{grid points} are the integer points in
$[1,n]\times[1,m]$, a \emph{unit segment} joins two grid points at distance one,
and a \emph{unit square} has four grid points as corners.
The \emph{contour} is the boundary of the rectangle $[1,n]\times[1,m]$.
We set position $(i,j)$ in correspondence with grid point $(j,i)$; then two adjacent
positions correspond to a unit segment, a cell corresponds to a unit square, and the
contour positions correspond to the grid points on the contour.
For an integer-grid rectangulation $P$, a unit segment
\emph{lies on a wall} of $P$ if it is contained in the boundary of some room.
The \emph{wall graph} $W(p)$ of a picture $p$ is the plane (undirected) graph whose
vertices are the grid points of the nonblank positions and whose edges are the unit
segments of the joined pairs; in Fig.~\ref{fig:thin-floorplan-example}(b), it is
formed by the drawn wall segments.

\emph{From pictures to rectangulations.}
Let $p\in L_{\mathrm{fp}}$.
By (a) and (b) of Def.~\ref{def:thin-floorplan}, every wall connection of $p$ belongs
to a joined pair, i.e., to an edge of $W(p)$. By (c) and (d), the unit segments of the
contour are edges of $W(p)$, and they form a cycle of $W(p)$, which we also call the
contour.
Every other vertex $x$ is labeled by $H$, $V$,
a T-junction or $J_4$, so it has an edge towards the
north or west and an edge towards the south or east.
Following such edges strictly decreases, respectively
increases, the sum of the coordinates, thus yielding
two paths from $x$ to the contour, which meet only at $x$
and end at distinct contour vertices.
After deleting any vertex of $W(p)$, the remaining
contour is connected, and every remaining internal
vertex is connected to it by at least one of its two
paths.
Hence $W(p)$ is 2-connected, and therefore every bounded face
is bounded by a simple cycle~\cite[Sect.~4.2]{Diestel2017}.

At a vertex of this cycle, the angle inside the face
is $90^\circ$ or $180^\circ$: an angle of $270^\circ$
would require a vertex with exactly two orthogonal
edges, i.e., a corner symbol, and these occur only at
the corners of the rectangle, where the face angle
is $90^\circ$.
Hence every bounded face is a rectangle.

No face has width one: otherwise its upper side would
be a single edge from $x$ to $y$, and the
first edges of its two vertical sides, from
$x$ down to $x'$ and from $y$ down to $y'$, would give
a cell with at least three joined sides, which is
impossible.
Height one is excluded symmetrically.
Thus the bounded faces of $W(p)$ are the rooms of a
rectangulation $P(p)$ of $[1,n]\times[1,m]$ with integer
vertices, in which every room has width and height at
least two, and whose unit segments lying on walls are exactly
the edges of $W(p)$.

\emph{From rectangulations to pictures.}
Conversely, let $P$ be such a rectangulation, and let
$p(P)$ label each position by the quadruple recording
which of the four unit segments at its grid point lie on walls of $P$,
or by $b$ if none does.
A grid point on a wall lies on the boundary of a room,
and hence has at least two incident unit segments on
that boundary.
A grid point at which exactly two unit segments, orthogonal
to each other, lie on walls must be a corner of the outer rectangle:
at an internal point, such a configuration would give
a room with a $270^\circ$ angle, whereas a non-corner
contour point has two collinear contour edges.
Hence $p(P)$ is a picture over $\Sigma$ satisfying
(a), (b) and (c), and two adjacent positions are joined in $p(P)$ exactly
when their unit segment lies on a wall of $P$.

For (d), suppose that two adjacent nonblank positions
$x,y$ are not joined, i.e., their unit segment
does not lie on a wall of $P$.
Then the segment, except for its endpoints, lies inside a room $R$,
while $x$ and $y$, being on walls, lie on the boundary of $R$.
If the segment is horizontal, its endpoints
lie on opposite vertical sides of $R$, so $R$
has width one; if it is vertical, $R$ has
height one.

For (e), the unit square of a cell with four joined sides contains no wall
in its interior, since walls consist of unit segments,
so it is a room of width and height one.
Both cases contradict the assumption on $P$,
so $p(P)\in L_{\mathrm{fp}}$.

\emph{Bijection.}
The unit segments lying on walls of $P$ are the edges of
$W(p(P))$, so $P(p(P))=P$.
Conversely, the unit segments lying on walls of $P(p)$ are the
edges of $W(p)$, and by (a) and (b) each symbol of $p$
records exactly the joined pairs containing its position,
so $p(P(p))=p$.
\end{proof}

    A thin floorplan picture is called \emph{slicible}
if the corresponding integer-grid rectangulation
is slicible.

We denote by $L_{\mathrm{slic}}\subseteq L_{\mathrm{fp}}$
the language of \textit{slicible thin floorplan
pictures}.

The following negative proposition echoes the one in \cite[Corollary 1]{DBLP:conf/dlt/CrespiReghizziRSP26} but differs in the representation of rectangulations.
\begin{proposition}[Non-locality of slicible floorplans]
    \label{cor:slice-not-local}
    The language $L_{\mathrm{slic}}$ of slicible
    thin floorplan pictures is not local.
\end{proposition}

\begin{proof}
Recall that no cell of a picture in $L_{\mathrm{fp}}$ has three or more joined sides (Observation~\ref{obs:three-sides}).
Let $w\in L_{\mathrm{fp}}$ be the picture of a windmill rectangulation scaled up by a
factor of two, so that any two junctions or corners are at distance at least two in
some coordinate; hence no $2\times2$ tile of $\widehat w$ contains two of them.
A tile containing a junction or corner $s$ is determined, by (a) and (d), by the
symbol of $s$, its position in the tile, and the position of $\#$; the other tiles
contain only parts of a single straight wall, blanks and $\#$.

Each of these configurations occurs in a slicible floorplan with at most four
rooms: straight walls, corners and contour T-junctions occur in a two-room floorplan,
internal T-junctions in a three-room one, and $J_4$ in the picture of
$(p_1\overt p_2)\ominus(p_3\overt p_4)$.
Hence every local language containing $L_{\mathrm{slic}}$ also contains
$w\notin L_{\mathrm{slic}}$, and $L_{\mathrm{slic}}$ is not local.
\end{proof}

\section{Slicible floorplans and C-closure}\label{sec:main_results}

To prove that the language of slicible thin floorplan pictures is recognizable, we first transform resolved and marked floorplans into directed grid graphs, preserving acyclicity of their channel graphs.
Then we derive closure of $\REC$ under C-closure using the reduction established in~\cite[Theorem 7]{DBLP:conf/dlt/CrespiReghizziRSP26}.

\subsection{A local directed-grid encoding of thin floorplans}
\label{subsec:fixed-tripling}

Given a thin floorplan, we construct a grid digraph  by means of a fixed local block substitution whose inverse preserves recognizability.
The construction requires a resolution of the four-way junctions, and  a marking identifying the first and last ordinary (i.e., non junction) wall pixels of each channel.

\paragraph*{Resolved and marked floorplans.}
We extend the thin-floorplan alphabet $\Sigma$ in formula ~\eqref{eq:thinAlphabet} by replacing the four-way junction symbol $J_4$ with two marked symbols $J_4^v$ and $J_4^h$, representing vertical and horizontal continuation, respectively, as specified by a resolution.

We also introduce the marked wall symbols
\; $
V^f,\ V^\ell,\ V^s,\qquad
H^f,\ H^\ell,\ H^s.
$ \;
where
the superscripts $f$ and $\ell$ mark the first and last ordinary  wall pixels of a channel, respectively, while $s$ marks a pixel that is both first and last. The unmarked symbols $V$ and $H$ are retained for the remaining wall pixels.

Let $\widetilde\Sigma$ denote the resulting alphabet,
\begin{equation}\label{eq:alphabetSigmaTilde}
\widetilde\Sigma = \left(\Sigma  \setminus  \{J_4\}\right) \, \cup\,  \{J_4^v, J_4^h, V^f,\ V^\ell,\ V^s,
H^f,\ H^\ell,\ H^s	\}
\end{equation}

 and let
\(
\pi:\widetilde\Sigma\longrightarrow\Sigma
\)
be the letter-to-letter projection that erases
the superscript of markings and  resolutions:
\begin{equation}\label{eq:projectionSigmaToSigmaTilde}
\begin{aligned}
    \pi(V^f)=\pi(V^\ell)=\pi(V^s)&=V,\\
    \pi(H^f)=\pi(H^\ell)=\pi(H^s)&=H, \qquad \text{$\pi$  is the identity on all other symbols.}\\
    \pi(J_4^v)=\pi(J_4^h)&=J_4,
\end{aligned}
\end{equation}

\begin{definition}[Local language of marking conditions]\label{def:languageOfMarkingConditions}
The language $L_{\mathrm{mark}}\subseteq \widetilde\Sigma^{++}$ is defined by the following \emph{marking conditions}:
\begin{enumerate}
	\item The ordinary wall pixels $H,V$ are marked according to their positions in the channels determined by the resolution.
	More precisely, a vertical wall pixel is the first ordinary pixel of its channel if and only if its northern neighbor is $T_N$ or $J_4^h$. It is the last ordinary pixel if and only if its southern neighbor is $T_S$ or $J_4^h$. It is labeled $V^f$, $V^\ell$, or $V^s$ according to whether it is first
	only, last only, or both; otherwise it is labeled $V$.
	\item Symmetrically, a horizontal wall pixel is the first ordinary pixel of its channel if and only if its western neighbor is $T_W$ or $J_4^v$, and the last if and only if its eastern neighbor is $T_E$ or $J_4^v$. Its label is determined analogously.
	\item All ordinary wall pixels  on the external contour remain unmarked.
\end{enumerate}
\end{definition}
Since these conditions depend only on adjacent symbols, the language $L_{\mathrm{mark}}$ is local.

The language of \emph{thin floorplans with marked channels} is defined as
\[
\widetilde L_{\mathrm{fp}}
=
\pi^{-1}(L_{\mathrm{fp}})
\cap L_{\mathrm{mark}}.
\]
Since inverse letter-to-letter projections
and intersections preserve locality,
$\widetilde L_{\mathrm{fp}}$ is local.

\begin{remark}\label{remark:projection_Pi}
Every floorplan  admits a resolution,
and for each resolution the markings are
uniquely determined. Hence,
\(
\pi(\widetilde L_{\mathrm{fp}})
=
L_{\mathrm{fp}}.
\)
\end{remark}

\par
\begin{figure}[t]
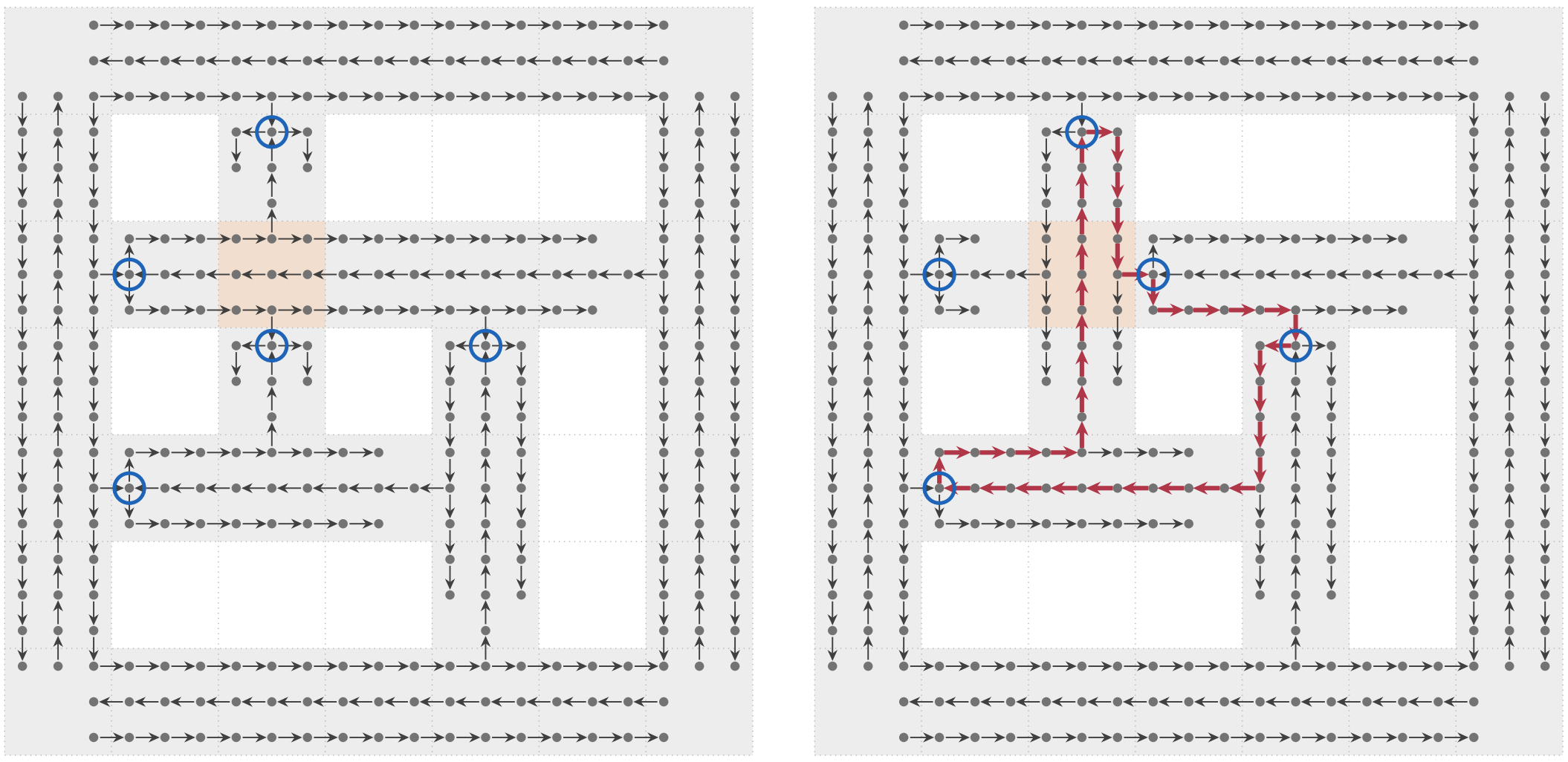

    \centering
    \begin{minipage}[t]{0.485\linewidth}
        \centering
        \resizebox{\linewidth}{!}{\input{fig-tripled-h}}
        \subcaption{Horizontal continuation ($J_4^h$): acyclic}\label{fig:run-tripled-h}
    \end{minipage}\hfill
    \begin{minipage}[t]{0.485\linewidth}
        \centering
        \resizebox{\linewidth}{!}{\input{fig-tripled-v}}
        \subcaption{Vertical continuation ($J_4^v$): a directed cycle}\label{fig:run-tripled-v}
    \end{minipage}
    \caption{The grid digraphs $\eta(\widetilde p)$ of the running example of
        Fig.~\ref{fig:running} for both resolutions. Dotted lines delimit the
        $3\times3$ blocks, shaded blocks are wall pixels (the four-way junction in
        orange), and circled pixels are the switching representatives $s_c$, which
        lie in the blocks of the first ordinary pixels of the channels.
        (a)~With horizontal continuation the digraph is acyclic.
        (b)~With vertical continuation the red cycle passes through the switching
        representatives of $c_1$, $c_2''$, $c_3$ and $c_4$, in this order,
        mirroring the cycle of Fig.~\ref{fig:running}(c)
        (Lemma~\ref{lem:fixed-tripled-routing}).}
    \label{fig:running-tripled}
\end{figure}

We now encode each picture of $\widetilde L_{\mathrm{fp}}$ by a grid digraph whose
acyclicity agrees with that of the resolved channel graph, so that
Theorem~\ref{thm:grid-dag-rec} can be applied.
A direct encoding using one-pixel-wide channels is problematic because,
in a grid digraph, any two directed paths through a common position
can be combined,
so information flows traversing the same pixels are mixed up.
Along a one-pixel-wide
channel, the precedences that the channel receives from its crosspieces and those that
it sends to its bases would share pixels, creating spurious directed paths with
spurious cycles. Although encodings with
edge crossing would avoid this, their acyclicity would  not
be recognizable~\cite{Kari2001}.
To overcome this problem, we substitute every pixel with a $3\times3$ block, so that each channel spawns
three parallel \emph{traces}: the central trace collects the incoming precedences and
leads them to a single pixel, to be called the \emph{switching representative} of the channel.
Starting from the representative,  the two lateral traces distribute the outgoing precedences, each towards
the bases on its own side (Fig.~\ref{fig:running-tripled}).  We call \emph{tripled} such a  grid digraph.
Since the substitution is
fixed, recognizability of the tripled grid transfers back to the original pictures in $\widetilde L_{\mathrm{fp}}$ (Theorem~\ref{thm:slic-rec}).

\paragraph*{The $3\times3$ directed blocks}

Recall that the symbols of the thin-wall alphabet  $\Sigma$ encode non-directed wall connections by quadruples in $\{0,1\}^4$ (Definition~\ref{def:thin-floorplan} and Table~\ref{tab:thin-wall-symbols} in Appendix~\ref{app:tables}).
Tripling, i.e., replacing a pixel by a block of size $(3,3) $,  replaces these connections with directed paths, encoded by quadruples $(\ell,r,u,d)$ in $\Delta=\{-1,0,1\}^4$, where $+1$ and $-1$ denote outgoing and incoming arcs, respectively.
Conversely, taking the componentwise absolute values of a directed label recovers its undirected connections, although the resulting quadruple need not belong to $\Sigma$.

For a vertical channel, the three traces occupy three adjacent columns, with the central trace in the middle; horizontal channels use three
adjacent rows.

To specify the directed $3\times3$ blocks, it is convenient to introduce the symbols
$\mathsf O=(0,0,0,0)$ (isolated pixel), $\mathsf D=(0,0,-1,1)$ (flow downwards), $\mathsf U=(0,0,1,-1)$ (flow upwards), $\mathsf Q=(0,0,-1,0)$ (sink, entered from above), $\mathsf L=(0,-1,0,1)$ (entered from the right, flowing downwards), $\mathsf R=(-1,0,0,1)$ (entered from the left, flowing downwards), $\mathsf E=(1,0,-1,1)$ (flow downwards with a branch to the left), $\mathsf W=(0,1,-1,1)$ (flow downwards with a branch to the right) and $\mathsf X=(1,1,-1,-1)$ (entered from above and below, leaving to the left and to the right); their graphical representations are in Table~\ref{tab:directed-labels} in Appendix~\ref{app:tables}.

\begin{definition}[tripled representation]\label{def:tripledPicture}
Define a fixed $3\times3$ block substitution
\(
\eta:\widetilde\Sigma
\longrightarrow \Delta^{3\times3};
\)
(recall $\widetilde\Sigma$ was defined in formula~\eqref{eq:alphabetSigmaTilde}) as follows: for $a\in\widetilde\Sigma$, we call the picture $\eta(a)$ the \emph{block} of $a$.
For the ordinary and marked vertical wall symbols, let

\begin{equation}
\label{eq:definitionBlockSubstitutionPart1}
\begin{aligned}
    \eta(V)&=
    \begin{pmatrix}
        \mathsf D&\mathsf U&\mathsf D\\
        \mathsf D&\mathsf U&\mathsf D\\
        \mathsf D&\mathsf U&\mathsf D
    \end{pmatrix},
    &
    \eta(V^f)&=
    \begin{pmatrix}
        \mathsf L&\mathsf X&\mathsf R\\
        \mathsf D&\mathsf U&\mathsf D\\
        \mathsf D&\mathsf U&\mathsf D
    \end{pmatrix},
    &
    \eta(V^\ell)&=
    \begin{pmatrix}
    	\mathsf D&\mathsf U&\mathsf D\\
    	\mathsf Q&\mathsf U&\mathsf Q\\
    	\mathsf O&\mathsf U&\mathsf O
    	\end{pmatrix},
    &
    \eta(V^s)&=
    \begin{pmatrix}
        \mathsf L&\mathsf X&\mathsf R\\
        \mathsf Q&\mathsf U&\mathsf Q\\
        \mathsf O&\mathsf U&\mathsf O
    \end{pmatrix}.
\end{aligned}
\end{equation}

For the vertical T-junction and resolved 4-junction symbols, let
\begin{equation}
	\label{eq:definitionBlockSubstitutionPart2}
\eta(T_E)=
\begin{pmatrix}
    \mathsf D&\mathsf U&\mathsf D\\
    \mathsf E&\mathsf U&\mathsf D\\
    \mathsf D&\mathsf U&\mathsf D
\end{pmatrix},
\qquad
\eta(T_W)=
\begin{pmatrix}
    \mathsf D&\mathsf U&\mathsf D\\
    \mathsf D&\mathsf U&\mathsf W\\
    \mathsf D&\mathsf U&\mathsf D
\end{pmatrix},
\qquad
 \eta(J_4^v)=
\begin{pmatrix} \mathsf D&\mathsf U&\mathsf D\\
    \mathsf E&\mathsf U&\mathsf W\\
    \mathsf D&\mathsf U&\mathsf D
\end{pmatrix}.
\end{equation}

The horizontal blocks are obtained by rotating these blocks counterclockwise by $90^\circ$, including their edge directions.

More precisely, define the rotation of a directed label by
\(
\operatorname{rot}((\ell,r,u,d))
=(u,d,r,\ell),
\)
and, for $M\in\Delta^{3\times3}$, define
\(
\bigl(\operatorname{rot}(M)\bigr)_{4-j,i}
=\operatorname{rot}(M_{i,j})
\qquad (1\le i,j\le3).
\)

Then
\[
\begin{aligned}
    \eta(H)&=\operatorname{rot}(\eta(V)),
    &\eta(H^f)&=\operatorname{rot}(\eta(V^f)),\\
    \eta(H^\ell)&=\operatorname{rot}(\eta(V^\ell)),
    &\eta(H^s)&=\operatorname{rot}(\eta(V^s)),\\
    \eta(T_N)&=\operatorname{rot}(\eta(T_E)),
    &\eta(T_S)&=\operatorname{rot}(\eta(T_W)),\\
    \eta(J_4^h)& = \operatorname{rot}\bigl(\eta(J_4^v)\bigr).
\end{aligned}
\]
Finally, $\eta(b)$ is the all-$\mathsf O$ block.

For each external corner $C$, the block $\eta(C)$ is defined to have no internal arcs: each pixel of $\eta(C)$ adjacent to the neighboring $\eta(H)$ or $\eta(V)$ block carries, towards that block, the component opposite to the one of the adjacent pixel, and all other components are zero. Thus no arc joins two pixels of the same corner block; at $C_{NE}$ and $C_{SW}$, one pixel passes a lateral contour trace from one side of the contour to the next. For instance,
\[
\eta(C_{NW})=
\begin{pmatrix}
    \mathsf O&\mathsf O&(0,1,0,0)\\
    \mathsf O&\mathsf O&(0,-1,0,0)\\
    (0,0,0,1)&(0,0,0,-1)&(0,1,0,1)
\end{pmatrix}.
\]

Extend $\eta$ to pictures by replacing each symbol with its corresponding $3\times3$ block
    thus transforming an $m\times n$ picture into a $3m\times3n$ picture, to be also called \emph{tripled} for short.
\end{definition}

In both $\eta(V^f)$ and $\eta(V^s)$, the
switching representative is the central pixel
of the first row, labeled $\mathsf X$.
It receives the branch of the upper crosspiece
directly from above and the central trace
from below, and connects them to the two
outgoing lateral traces.
In $\eta(V^s)$, which encodes a
 channel with only
one ordinary wall pixel, both lateral traces terminate
within the block, without connecting to
adjacent blocks.

The block $\eta(J_4^v)$ combines the two outgoing branches of $\eta(T_E)$ and $\eta(T_W)$, while preserving the three vertical directed paths. Thus it realizes the resolution with vertical continuation without changing the geometry of the floorplan.

Figure~\ref{fig:running-tripled} shows two tripled pictures representing the grid digraphs of the running example (Figure~\ref{fig:running}), which differs in the continuations applied to resolve four-way junctions.

\providecolor{runRed}{RGB}{176,55,71}
\providecolor{runBlue}{RGB}{30,100,185}
\providecolor{runJ}{RGB}{190,103,31}

The following lemma relates the floorplan pictures with marked channels  (Definition~\ref{def:languageOfMarkingConditions}) with the corresponding tripled pictures.
Notice that we identify a floorplan picture with the rectangulation it represents when referring to its channel graph.
\begin{lemma}[Floorplan and tripled pictures]\label{lem:fixed-tripled-routing}\,

    For every picture $\widetilde p\in\widetilde L_{\mathrm{fp}}$, the tripled picture $\eta(\widetilde p)$ is a valid encoding of a  grid digraph.

    Let $p=\pi(\widetilde p)$, where $\pi:\widetilde\Sigma\longrightarrow\Sigma$ is the projection defined in Eq.~\eqref{eq:alphabetSigmaTilde},\eqref{eq:projectionSigmaToSigmaTilde}. Let $\sigma_{\widetilde p}$ be the resolution encoded by the marked four-way junctions of $\widetilde p$. Then
    \[
    \eta(\widetilde p)\in L_{\mathrm{dag}}
    \quad\Longleftrightarrow\quad
    G_{\mathrm{ch}}(p,\sigma_{\widetilde p})
    \text{ is acyclic},
    \]
    in other words  the tripled picture belongs to the  language of
    valid encodings of acyclic directed grid graphs if and only if the channel graph of the rectangulation (Definition~\ref{def:resolution}) is acyclic.
\end{lemma}

\begin{proof}

     The proof has three steps. First, we show that the blocks
 of adjacent positions fit together, so that
 $\eta(\widetilde p)$ is a valid encoding
 (\emph{Interfaces and validity}). Second, we split the
 encoded digraph into one gadget per internal channel and
 one for the contour, show that each gadget is acyclic, and
 show that the arcs between gadgets mirror the arcs of the
 channel graph. Third, we establish the equivalence of
 acyclicity in the two graphs (\emph{Equivalence}).

	By Lemma~\ref{lem:thin-floorplan-local} we identify $p$
	with its rectangulation.
	Under the resolution $\sigma_{\widetilde p}$, an internal
	vertical channel $c$ occupies a vertical sequence of pixels
	whose two end pixels are junctions where $c$ terminates
	($T_N$ or $J_4^h$ above, $T_S$ or $J_4^h$ below)
	and whose inner pixels are ordinary pixels ($V$, possibly
	marked) and lateral junctions ($T_E$, $T_W$, $J_4^v$),
	where $c$ is the crosspiece; horizontal channels are
	symmetric.

	If a pixel adjacent to an end pixel of a channel,
	along the channel, were itself a junction, the two
	pixels would have orthogonal wall connections on
	the same side of the channel. This would produce a
	cell with at least three joined sides, which is
	impossible by Observation~\ref{obs:three-sides}.
	Hence the pixels immediately adjacent to the end pixels
	are ordinary. Every channel therefore has at least one
	ordinary pixel, and every lateral junction lies strictly
	between its first and last ordinary pixels.
	In particular, a channel with a single ordinary pixel
	has no lateral junction.

	\emph{Interfaces and validity.}
	For a block $M\in\Delta^{3\times3}$ and one of its sides,
	the \emph{interface} of that side is the triple of
	components, pointing across that side, of the three
	pixels of $M$ along it.
	Let $t=(1,-1,1)$, $e=(0,-1,0)$, $\beta=(0,1,0)$
	and $\mathbf{0}=(0,0,0)$.
	The interfaces of the vertical blocks are
	\[
	\begin{array}{l|ccccccc}
		& \eta(V) & \eta(V^f) & \eta(V^\ell) & \eta(V^s)
		& \eta(T_E) & \eta(T_W) & \eta(J_4^v)\\\hline
		\text{top}    & -t & e & -t & e & -t & -t & -t\\
		\text{bottom} &  t & t &  e & e &  t &  t &  t\\
		\text{left}   & \mathbf{0} & \mathbf{0}
		& \mathbf{0} & \mathbf{0}
		& \beta & \mathbf{0} & \beta\\
		\text{right}  & \mathbf{0} & \mathbf{0}
		& \mathbf{0} & \mathbf{0}
		& \mathbf{0} & \beta & \beta
	\end{array}
	\]
	Since all these interface triples are palindromic,
	rotation gives those of the horizontal blocks:
	the top, bottom, left and right interfaces of
	$\eta(H^{\ast})=\operatorname{rot}(\eta(V^{\ast}))$
	are the right, left, top and bottom interfaces of
	$\eta(V^{\ast})$, respectively, and similarly for
	$T_N,T_S,J_4^h$.
	All interfaces of $\eta(b)$ are $\mathbf{0}$.
	Within every block, the facing components of adjacent
	pixels are negatives of each other, and an interface
	is nonzero exactly when the corresponding floorplan
	symbol has a wall connection on that side.

	Hence $\eta(\widetilde p)$ is a valid encoding iff all
	outer interfaces are $\mathbf{0}$ and, for any two
	adjacent positions, the facing interfaces are opposite,
	i.e., they are $t$ and $-t$, or $\beta$ and $e$,
	or both $\mathbf{0}$.
	Outer interfaces are $\mathbf{0}$ by condition~(b) of
	Definition~\ref{def:thin-floorplan}, applied to
	$p=\pi(\widetilde p)$, and facing interfaces of positions
	that are not joined are $\mathbf{0}$ by condition~(a).
	The corner blocks match their neighbors by definition,
	since these neighbors are unmarked straight wall pixels:
	they are contour positions joined to the corner by
	conditions (c) and (d), and they are not junctions by
	Observation~\ref{obs:three-sides}.

	Consider then two joined positions labeled $a$ and $b$,
	with $a$ above $b$, neither a corner symbol.
	The bottom interface of $\eta(a)$ is $\beta$ if
	$a\in\{T_N,J_4^h\}$, $e$ if $a\in\{V^\ell,V^s\}$,
	and $t$ otherwise; the top interface of $\eta(b)$
	is $\beta$ if $b\in\{T_S,J_4^h\}$, $e$ if
	$b\in\{V^f,V^s\}$, and $-t$ otherwise.
	By the marking conditions,
	$b\in\{V^f,V^s\}$ iff $a\in\{T_N,J_4^h\}$,
	and $a\in\{V^\ell,V^s\}$ iff $b\in\{T_S,J_4^h\}$;
	moreover, $a\in\{T_N,J_4^h\}$ and
	$b\in\{T_S,J_4^h\}$ cannot hold together,
	since $a$ and $b$ would then end a channel without
	ordinary pixels.
	So the facing interfaces are $\beta$ and $e$,
	or $e$ and $\beta$, or $t$ and $-t$.
	Horizontally adjacent positions are symmetric.

	\emph{Gadgets.}
	Write $G$ for the digraph encoded by $\eta(\widetilde p)$.
	For an internal channel $c$, its \emph{gadget} $G_c$
	is the subgraph of $G$ induced by the blocks of the
	pixels of $c$ other than its two end junctions;
	in particular, the block of a lateral junction belongs
	to the gadget of its crosspiece.
	The \emph{contour gadget} $G_\partial$ is induced by
	the blocks of the contour.
	The gadgets are pairwise vertex-disjoint, and every
	vertex of $G$ outside the gadgets is isolated.

	\emph{Arcs between gadgets.}
	By the interface analysis, an arc joining two distinct
	gadgets crosses a pair of facing interfaces $\beta$
	and $e$: it leaves the gadget of a crosspiece $c$,
	or $G_\partial$, at a junction, and enters the gadget
	of the channel $c'$ terminating there.
	Hence the arcs between internal gadgets correspond
	one-to-one to the arcs $c\to c'$ of
	$G_{\mathrm{ch}}(p,\sigma_{\widetilde p})$,
	and no arc enters $G_\partial$ from another gadget.

	\emph{Inside a gadget.}
	For a vertical channel $c$, the nonisolated part
	of $G_c$ consists of the central trace, a directed
	path flowing upwards and ending at the switching
	representative $s_c$ (the pixel $\mathsf X$ of its
	$V^f$- or $V^s$-block), the two lateral traces,
	directed paths ending at the sinks $\mathsf Q$,
	and two arcs from $s_c$ to the first vertices of
	the lateral traces.
	The three traces are pairwise vertex-disjoint;
	horizontal channels are symmetric.
	Thus $G_c$ is acyclic.
	Every arc entering $G_c$ from another gadget ends
	on the central trace, and every arc leaving $G_c$
	starts on a lateral trace; hence every entry vertex
	of $G_c$ reaches $s_c$, and $s_c$ reaches every
	exit vertex.

	The contour gadget is acyclic: its lateral traces
	flow eastwards or southwards, including at their
	shared corner vertices, so every arc belonging to
	a lateral trace strictly increases the sum of the
	coordinates.
	Its central traces are directed paths, vertex-disjoint
	from one another and from the lateral traces, and
	joined to them by no arc.

	\emph{Equivalence.}
	Let $C$ be a directed cycle of $G$.
	Since no arc enters $G_\partial$ from another gadget
	and $G_\partial$ is acyclic, $C$ avoids $G_\partial$;
	since each $G_c$ is acyclic, $C$ meets at least two
	internal gadgets.
	Mapping every vertex of $C$ to the channel of its
	gadget and suppressing consecutive repetitions,
	cyclically, yields
	a nonempty closed directed walk in $G_{\mathrm{ch}}$,
	which therefore contains a directed cycle.

	Conversely, let $c_0\to c_1\to\dots\to c_k=c_0$
	be a directed cycle of $G_{\mathrm{ch}}$, and let
	$a_i$, for $1\leq i\leq k$, be the arc of $G$
	from $G_{c_{i-1}}$ to $G_{c_i}$ corresponding to
	$c_{i-1}\to c_i$.
	Set $a_{k+1}=a_1$.
	Inside $G_{c_i}$, the head of $a_i$ reaches $s_{c_i}$,
	which reaches the tail of $a_{i+1}$.
	Concatenating these paths with the arcs $a_i$ yields
	a nonempty closed directed walk in $G$, which
	contains a directed cycle.
\end{proof}

\begin{theorem}[Recognizability of slicible floorplans]
	\label{thm:slic-rec}\,

	The language $L_{\mathrm{slic}}$ of
	slicible thin floorplan pictures
	is recognizable.

\end{theorem}

\begin{proof}
        Let $K$ be the language \[ K=\widetilde L_{\mathrm{fp}} \cap\eta^{-1}(L_{\mathrm{dag}}). \] We show that $K$ is recognizable.
    Consider a tiling system recognizing
    $L_{\mathrm{dag}}$, with local alphabet
    $\Gamma$ and projection $\rho$.
    At each position labeled $a\in\widetilde\Sigma$,
    we guess a $3\times3$ picture $B$ over $\Gamma$
    such that $\rho(B)=\eta(a)$.
    The local alphabet of the new tiling system thus consists of
    pairs $(a,B)$ satisfying this condition.

    Every $2\times2$ tile of the expanded witness involves at most the guessed pictures at a $2\times2$ arrangement of neighboring positions. Thus all constraints of the tiling system, including those at the external border, can be checked locally on the original grid, together with the local conditions defining
    $\widetilde L_{\mathrm{fp}}$. Hence $K\in\mathrm{REC}$.

    By Lemma~\ref{lem:fixed-tripled-routing}, \[ K= \bigl\{ \widetilde p\in\widetilde L_{\mathrm{fp}}: G_{\mathrm{ch}}(\pi(\widetilde p), \sigma_{\widetilde p}) \text{ is acyclic} \bigr\}. \] Since every resolution uniquely determines the markings, Theorem~\ref{theor:general-channel-graph} gives
\[
L_{\mathrm{slic}}=\pi(K).
\]
Closure of $\mathrm{REC}$ under projection completes the proof.
    \end{proof}

\subsection{C-closure of recognizable picture languages}

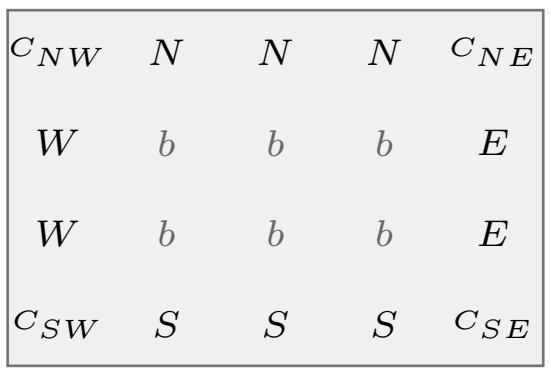
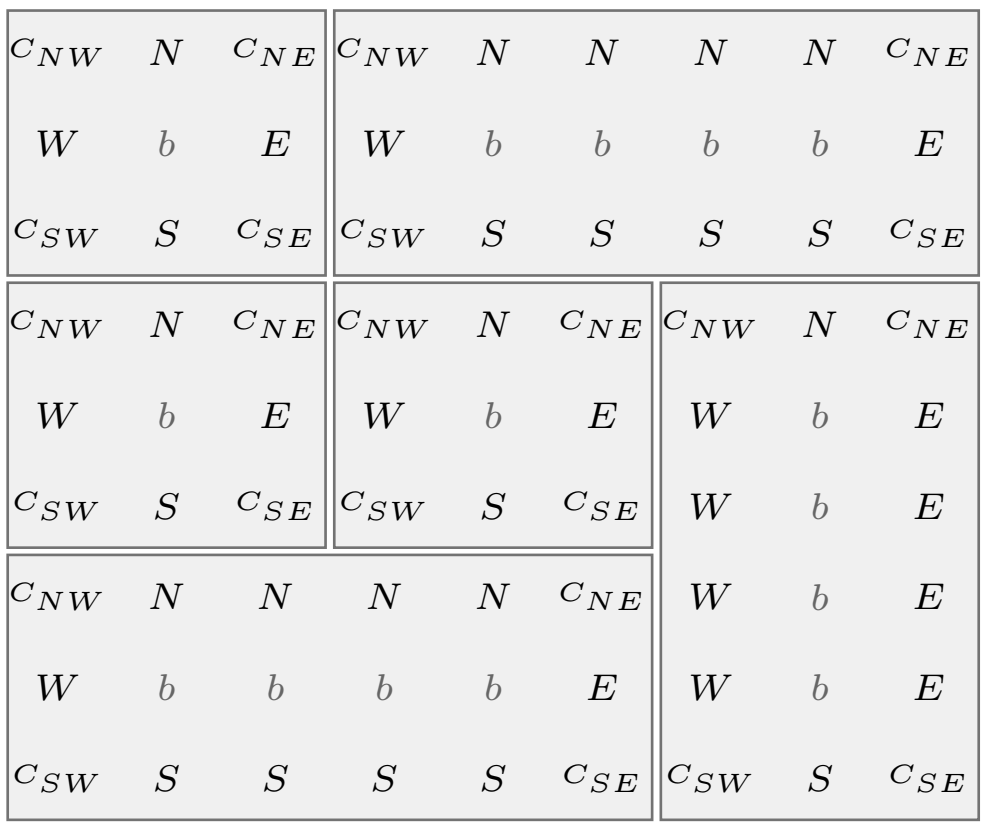
\begin{figure}[t]
    \centering
    \begin{minipage}[b]{0.3\linewidth}
        \centering
\begin{tikzpicture}[x=7.2mm,y=-6mm]
\fill[black!6] (0.04,0.04) rectangle (4.96,3.96);
\draw[black!55,line width=.5pt] (0.04,0.04) rectangle (4.96,3.96);
\node[font=\tiny,inner sep=0pt] at (0.5,0.5) {$C_{NW}$};
\node[font=\scriptsize] at (1.5,0.5) {$N$};
\node[font=\scriptsize] at (2.5,0.5) {$N$};
\node[font=\scriptsize] at (3.5,0.5) {$N$};
\node[font=\tiny,inner sep=0pt] at (4.5,0.5) {$C_{NE}$};
\node[font=\scriptsize] at (0.5,1.5) {$W$};
\node[font=\scriptsize,text=black!60] at (1.5,1.5) {$b$};
\node[font=\scriptsize,text=black!60] at (2.5,1.5) {$b$};
\node[font=\scriptsize,text=black!60] at (3.5,1.5) {$b$};
\node[font=\scriptsize] at (4.5,1.5) {$E$};
\node[font=\scriptsize] at (0.5,2.5) {$W$};
\node[font=\scriptsize,text=black!60] at (1.5,2.5) {$b$};
\node[font=\scriptsize,text=black!60] at (2.5,2.5) {$b$};
\node[font=\scriptsize,text=black!60] at (3.5,2.5) {$b$};
\node[font=\scriptsize] at (4.5,2.5) {$E$};
\node[font=\tiny,inner sep=0pt] at (0.5,3.5) {$C_{SW}$};
\node[font=\scriptsize] at (1.5,3.5) {$S$};
\node[font=\scriptsize] at (2.5,3.5) {$S$};
\node[font=\scriptsize] at (3.5,3.5) {$S$};
\node[font=\tiny,inner sep=0pt] at (4.5,3.5) {$C_{SE}$};
\end{tikzpicture}
        \subcaption{A picture of $L_{\mathrm{basic}}$}\label{fig:dw-basic}
    \end{minipage}\hfil
    \begin{minipage}[b]{0.5\linewidth}
        \centering
\begin{tikzpicture}[x=7.2mm,y=-6mm]
\fill[black!6] (0.04,0.04) rectangle (2.96,2.96);
\draw[black!55,line width=.5pt] (0.04,0.04) rectangle (2.96,2.96);
\fill[black!6] (3.04,0.04) rectangle (8.96,2.96);
\draw[black!55,line width=.5pt] (3.04,0.04) rectangle (8.96,2.96);
\fill[black!6] (0.04,3.04) rectangle (2.96,5.96);
\draw[black!55,line width=.5pt] (0.04,3.04) rectangle (2.96,5.96);
\fill[black!6] (3.04,3.04) rectangle (5.96,5.96);
\draw[black!55,line width=.5pt] (3.04,3.04) rectangle (5.96,5.96);
\fill[black!6] (6.04,3.04) rectangle (8.96,8.96);
\draw[black!55,line width=.5pt] (6.04,3.04) rectangle (8.96,8.96);
\fill[black!6] (0.04,6.04) rectangle (5.96,8.96);
\draw[black!55,line width=.5pt] (0.04,6.04) rectangle (5.96,8.96);
\node[font=\tiny,inner sep=0pt] at (0.5,0.5) {$C_{NW}$};
\node[font=\scriptsize] at (1.5,0.5) {$N$};
\node[font=\tiny,inner sep=0pt] at (2.5,0.5) {$C_{NE}$};
\node[font=\tiny,inner sep=0pt] at (3.5,0.5) {$C_{NW}$};
\node[font=\scriptsize] at (4.5,0.5) {$N$};
\node[font=\scriptsize] at (5.5,0.5) {$N$};
\node[font=\scriptsize] at (6.5,0.5) {$N$};
\node[font=\scriptsize] at (7.5,0.5) {$N$};
\node[font=\tiny,inner sep=0pt] at (8.5,0.5) {$C_{NE}$};
\node[font=\scriptsize] at (0.5,1.5) {$W$};
\node[font=\scriptsize,text=black!60] at (1.5,1.5) {$b$};
\node[font=\scriptsize] at (2.5,1.5) {$E$};
\node[font=\scriptsize] at (3.5,1.5) {$W$};
\node[font=\scriptsize,text=black!60] at (4.5,1.5) {$b$};
\node[font=\scriptsize,text=black!60] at (5.5,1.5) {$b$};
\node[font=\scriptsize,text=black!60] at (6.5,1.5) {$b$};
\node[font=\scriptsize,text=black!60] at (7.5,1.5) {$b$};
\node[font=\scriptsize] at (8.5,1.5) {$E$};
\node[font=\tiny,inner sep=0pt] at (0.5,2.5) {$C_{SW}$};
\node[font=\scriptsize] at (1.5,2.5) {$S$};
\node[font=\tiny,inner sep=0pt] at (2.5,2.5) {$C_{SE}$};
\node[font=\tiny,inner sep=0pt] at (3.5,2.5) {$C_{SW}$};
\node[font=\scriptsize] at (4.5,2.5) {$S$};
\node[font=\scriptsize] at (5.5,2.5) {$S$};
\node[font=\scriptsize] at (6.5,2.5) {$S$};
\node[font=\scriptsize] at (7.5,2.5) {$S$};
\node[font=\tiny,inner sep=0pt] at (8.5,2.5) {$C_{SE}$};
\node[font=\tiny,inner sep=0pt] at (0.5,3.5) {$C_{NW}$};
\node[font=\scriptsize] at (1.5,3.5) {$N$};
\node[font=\tiny,inner sep=0pt] at (2.5,3.5) {$C_{NE}$};
\node[font=\tiny,inner sep=0pt] at (3.5,3.5) {$C_{NW}$};
\node[font=\scriptsize] at (4.5,3.5) {$N$};
\node[font=\tiny,inner sep=0pt] at (5.5,3.5) {$C_{NE}$};
\node[font=\tiny,inner sep=0pt] at (6.5,3.5) {$C_{NW}$};
\node[font=\scriptsize] at (7.5,3.5) {$N$};
\node[font=\tiny,inner sep=0pt] at (8.5,3.5) {$C_{NE}$};
\node[font=\scriptsize] at (0.5,4.5) {$W$};
\node[font=\scriptsize,text=black!60] at (1.5,4.5) {$b$};
\node[font=\scriptsize] at (2.5,4.5) {$E$};
\node[font=\scriptsize] at (3.5,4.5) {$W$};
\node[font=\scriptsize,text=black!60] at (4.5,4.5) {$b$};
\node[font=\scriptsize] at (5.5,4.5) {$E$};
\node[font=\scriptsize] at (6.5,4.5) {$W$};
\node[font=\scriptsize,text=black!60] at (7.5,4.5) {$b$};
\node[font=\scriptsize] at (8.5,4.5) {$E$};
\node[font=\tiny,inner sep=0pt] at (0.5,5.5) {$C_{SW}$};
\node[font=\scriptsize] at (1.5,5.5) {$S$};
\node[font=\tiny,inner sep=0pt] at (2.5,5.5) {$C_{SE}$};
\node[font=\tiny,inner sep=0pt] at (3.5,5.5) {$C_{SW}$};
\node[font=\scriptsize] at (4.5,5.5) {$S$};
\node[font=\tiny,inner sep=0pt] at (5.5,5.5) {$C_{SE}$};
\node[font=\scriptsize] at (6.5,5.5) {$W$};
\node[font=\scriptsize,text=black!60] at (7.5,5.5) {$b$};
\node[font=\scriptsize] at (8.5,5.5) {$E$};
\node[font=\tiny,inner sep=0pt] at (0.5,6.5) {$C_{NW}$};
\node[font=\scriptsize] at (1.5,6.5) {$N$};
\node[font=\scriptsize] at (2.5,6.5) {$N$};
\node[font=\scriptsize] at (3.5,6.5) {$N$};
\node[font=\scriptsize] at (4.5,6.5) {$N$};
\node[font=\tiny,inner sep=0pt] at (5.5,6.5) {$C_{NE}$};
\node[font=\scriptsize] at (6.5,6.5) {$W$};
\node[font=\scriptsize,text=black!60] at (7.5,6.5) {$b$};
\node[font=\scriptsize] at (8.5,6.5) {$E$};
\node[font=\scriptsize] at (0.5,7.5) {$W$};
\node[font=\scriptsize,text=black!60] at (1.5,7.5) {$b$};
\node[font=\scriptsize,text=black!60] at (2.5,7.5) {$b$};
\node[font=\scriptsize,text=black!60] at (3.5,7.5) {$b$};
\node[font=\scriptsize,text=black!60] at (4.5,7.5) {$b$};
\node[font=\scriptsize] at (5.5,7.5) {$E$};
\node[font=\scriptsize] at (6.5,7.5) {$W$};
\node[font=\scriptsize,text=black!60] at (7.5,7.5) {$b$};
\node[font=\scriptsize] at (8.5,7.5) {$E$};
\node[font=\tiny,inner sep=0pt] at (0.5,8.5) {$C_{SW}$};
\node[font=\scriptsize] at (1.5,8.5) {$S$};
\node[font=\scriptsize] at (2.5,8.5) {$S$};
\node[font=\scriptsize] at (3.5,8.5) {$S$};
\node[font=\scriptsize] at (4.5,8.5) {$S$};
\node[font=\tiny,inner sep=0pt] at (5.5,8.5) {$C_{SE}$};
\node[font=\tiny,inner sep=0pt] at (6.5,8.5) {$C_{SW}$};
\node[font=\scriptsize] at (7.5,8.5) {$S$};
\node[font=\tiny,inner sep=0pt] at (8.5,8.5) {$C_{SE}$};
\end{tikzpicture}
        \subcaption{The running example}\label{fig:dw-running}
    \end{minipage}
    \caption{Double-wall pictures: (a) a picture of $L_{\mathrm{basic}}$;
        (b) the rectangulation of Fig.~\ref{fig:run-rect} as a picture of
        $L_{\mathrm{basic}}^{++}$, in which every room has its own contour
        (shading marks the rooms). Since the rectangulation is slicible
        (Fig.~\ref{fig:run-gh}), the picture belongs to
        $L_{\mathrm{basic}}^{\ominus\overt+}$.}
    \label{fig:double-wall}
\end{figure}

We now derive closure of $\REC$ under C-closure from the recognizability of slicible floorplans, using the reduction of~\cite[Theorem~7]{DBLP:conf/dlt/CrespiReghizziRSP26}. That reduction is formulated for a representation of rectangulations, called \emph{double wall}, which moderately differs from the thin one we have used so far.
 It suffices to establish recognizability of the C-closure of the language, called $L_{\mathrm{basic}}$, of bordered rectangular pictures with blank
interiors. Its C-closure represents slicible floorplans in the double-wall representation, as illustrated in Figure~\ref{fig:double-wall}.

The alphabet $\Xi$ of  the double-wall representation~\cite{DBLP:conf/dlt/CrespiReghizziRSP26}  is quite similar:
\[
\Xi=\{b,N,E,S,W,C_{NE},C_{NW},C_{SE},C_{SW}\}.
\]
The symbols $N,E,S,W$ denote positions on the top, right, bottom, and left sides of a room, respectively, while $C_{NE},C_{NW},C_{SE},C_{SW}$ denote the four corners. The symbol $b$ denotes a blank interior pixel.

The language $L_{\mathrm{basic}}$ consists of rectangular pictures whose contour is labeled by the corresponding side and corner symbols, and whose interior is entirely labeled $b$. Each picture has at least one interior row and column. Its C-closure $L_{\mathrm{basic}}^{\ominus\overt+}$ represents
the slicible floorplans~\cite{DBLP:conf/dlt/CrespiReghizziRSP26}
in the double-wall representation.

Reference~\cite{DBLP:conf/dlt/CrespiReghizziRSP26} leaves the recognizability of $L_{\mathrm{basic}}^{\ominus\overt+}$ open; we now derive it from Theorem~\ref{thm:slic-rec}.

\begin{lemma}\label{lem:double-thin}
    The language
    $L_{\mathrm{basic}}^{\ominus\overt+}$
    of slicible floorplans in the double-wall
    representation is recognizable.
\end{lemma}

\begin{proof}
    Let $D_{\mathrm{fp}}=L_{\mathrm{basic}}^{++}$
        denote the local language of all valid floorplan pictures in the double-wall representation.
   Note that $L_{\mathrm{basic}}^{\ominus\overt+}\subsetneq D_{\mathrm{fp}}$, since $D_{\mathrm{fp}}$ also contains windmills.

    For $p\in D_{\mathrm{fp}}$ of size $m\times n$, we construct a thin-wall picture $\chi(p)$ of size $(2m+1)\times(2n+1)$ representing the same rectangular partition. Index the positions of $p$ starting at $(1,1)$, and those of the bordered picture $\widehat p$ starting at $(0,0)$.

    Two horizontally or vertically adjacent positions of $\widehat p$ are separated by a wall if they belong to distinct rooms or if exactly one of them contains $\#$. This condition is determined by their double-wall symbols.

    For each $2\times2$ tile of $\widehat p$ with upper-left position $(i,j)$, $0\leq i\leq m$, $0\leq j\leq n$, place at position $(2i+1,2j+1)$ of $\chi(p)$ the symbol $(\ell,r,u,d)$ determined as follows.
    The component $\ell$ (respectively, $r$) is
    $1$ if the two positions in the left
    (respectively, right) column of the tile
    are separated by a wall, and $0$ otherwise.
    Similarly, $u$ and $d$ are determined by
    the pairs of positions in the top and
    bottom rows of the tile, respectively.

For example, the tile
\(
\begin{pmatrix}
    C_{NE}&C_{NW}\\
    E&W
\end{pmatrix}
\)
produces the symbol $V=(0,0,1,1)$.
The tiles
\(
\begin{pmatrix}
    S&S\\
    C_{NE}&C_{NW}
\end{pmatrix}
\)
and
\(
\begin{pmatrix}
    \#&\#\\
    C_{NE}&C_{NW}
\end{pmatrix}
\)
both produce $T_N=(1,1,0,1)$, while the tiles
\(
\begin{pmatrix}
    S&S\\
    N&N
\end{pmatrix},
\begin{pmatrix}
    S&S\\
    \#&\#
\end{pmatrix}
\)
both produce $H=(1,1,0,0)$.
The tile
\(
\begin{pmatrix}
    N&N\\
    b&b
\end{pmatrix}
\)
produces $b=(0,0,0,0)$.
Finally, the tile
\(
\begin{pmatrix}
    C_{SE}&C_{SW}\\
    C_{NE}&C_{NW}
\end{pmatrix}
\)
produces the four-way junction $J_4=(1,1,1,1)$.

    At each intermediate position $(2i+1,2j)$, with $0\leq i\leq m$ and $1\leq j\leq n$, place $H$ if $(i,j)$ and $(i+1,j)$ are separated by a wall, and $b$ otherwise. Symmetrically, at each intermediate position $(2i,2j+1)$, with $1\leq i\leq m$ and $0\leq j\leq n$, place $V$ if $(i,j)$ and $(i,j+1)$
    are separated by a wall, and $b$ otherwise. All positions $(2i,2j)$, with $1\leq i\leq m$ and $1\leq j\leq n$, are labeled $b$.

    This construction also generates the external contour of $\chi(p)$. As usual, the bordered picture $\widehat{\chi(p)}$ is obtained by surrounding $\chi(p)$ with the boundary marker $\#$.

    By construction, $\chi(p)$ records at each grid point which of its unit segments lie on walls of the rectangulation of $p$ scaled by a factor two, in which a room of size $h\times w$ in the double-wall representation has width $2w$ and height $2h$, both at least six. Hence $\chi(p)\in L_{\mathrm{fp}}$ by Lemma~\ref{lem:thin-floorplan-local}.

    The conversion preserves the rectangular partition up to a uniform change of scale. In particular, complete horizontal and vertical cuts correspond in both directions, also within every subrectangle of a recursive decomposition. Therefore,
        \[
        p\in L_{\mathrm{basic}}^{\ominus\overt+}
        \quad\Longleftrightarrow\quad
        \chi(p)\in L_{\mathrm{slic}}
        \qquad(p\in D_{\mathrm{fp}}).
        \]

        We now show that, for every recognizable
        thin-wall language $K$, the language
        \[
        \chi^{-1}(K)
        =
        \{p\in D_{\mathrm{fp}}:\chi(p)\in K\}
        \]
        is recognizable.

        Let $K$ be recognized by a tiling system
        with local alphabet $\Gamma$ and
        letter-to-letter projection $\rho$.
        We construct a tiling system on the original
        grid that guesses a recognition witness
        for $\chi(p)$.

        At each position $(i,j)$ of $p$, an auxiliary
    symbol stores a $3\times3$ \emph{window} over $\Gamma$
    corresponding to positions
    \(
    [2i-1,2i+1]\times[2j-1,2j+1]
    \)
    of the expanded witness.

        Windows stored at horizontally or vertically adjacent positions overlap in one column or row, respectively. The tiling system requires these overlaps to agree. Thus the stored windows determine a unique witness picture of size $(2m+1)\times(2n+1)$.

    The system also checks that the projection under $\rho$ of this witness is $\chi(p)$. By construction, each symbol of $\chi(p)$ is determined by a $2\times2$ tile, a domino, or a single position of $\widehat p$. Thus these checks can be enforced by $2\times2$ tiles on the original grid.

    Every internal $2\times2$ tile of the expanded witness is contained in at least one stored window. The tiles involving the external $\#$-border of the witness are checked using the windows stored along the corresponding sides and at the corners of the original picture.

    All these requirements involve only bounded neighborhoods and can therefore be enforced by a tiling system. The local rules defining $D_{\mathrm{fp}}$ are imposed simultaneously. It follows that
        \(
        \chi^{-1}(K)
        \in\mathrm{REC}.
        \)

        Taking $K=L_{\mathrm{slic}}$, which belongs
        to \REC\ by
        Theorem~\ref{thm:slic-rec}, we obtain
        \(
        L_{\mathrm{basic}}^{\ominus\overt+}
        =
        \chi^{-1}(L_{\mathrm{slic}})
        \in\mathrm{REC}.
        \)

\end{proof}
We are ready for the final result.
\begin{theorem}[Closure of \REC\ under C-closure]
        \label{thm:rec-c-closure}

        For every finite alphabet $\Omega$ and
        every recognizable picture language
        $R\subseteq\Omega^{++}$, its C-closure
    $R^{\ominus\overt+}$ is recognizable.

\end{theorem}

\begin{proof}
	By~\cite[Theorem~7]{DBLP:conf/dlt/CrespiReghizziRSP26},
	recognizability of
	$L_{\mathrm{basic}}^{\ominus\overt+}$
	implies recognizability of
	$R^{\ominus\overt+}$ for every
	$R\in\REC$.
	The hypothesis holds by
	Lemma~\ref{lem:double-thin}.
\end{proof}

\section{Conclusion}\label{sec:conclusion}

We have established that recognizable picture languages are closed under C-closure, resolving a long-standing open problem. The proof connects picture-language theory with the theory of rectangulations, using acyclic directed grid graphs to recognize slicible floorplans.

One possible consequence is the extension of regular-expression formalisms for picture languages, such as those proposed by Matz~\cite{DBLP:conf/stacs/Matz97}, with C-closure as an additional operator. Our result guarantees that this extension preserves recognizability. Investigating its expressive
power remains an interesting direction for future work.

\par\noindent\textbf{Acknowledgment}. We thank Antonio Restivo for clarifying discussions of this and related problems.

\bibliographystyle{plain}
\bibliography{automatabib}

\appendix

\section{Symbols and regular expressions}\label{app:tables}

This appendix collects the abbreviations used for the labels of $\Delta$ and for the
thin-wall alphabet $\Sigma$, and describes the rows and columns of the pictures of
$L_{\mathrm{fp}}$ (Definition~\ref{def:thin-floorplan}) by means of regular expressions.

\bgroup
\def\arraystretch{1.5}
\begin{table}[t]
	\begin{center}
		\begin{tabular}{ccc@{\qquad}ccc}
            \hline
            Abbreviation & Directed label & Graphical &
            Abbreviation & Directed label & Graphical \\
            \hline
            $\mathsf O$ & $(0,0,0,0)$   & $\cdot$
            & $\mathsf Q$ & $(0,0,-1,0)$ & \DD{0}{0}{-1}{0} \\

            $\mathsf D$ & $(0,0,-1,1)$  & \DD{0}{0}{-1}{1}
            & $\mathsf U$ & $(0,0,1,-1)$ & \DD{0}{0}{1}{-1} \\

            $\mathsf L$ & $(0,-1,0,1)$  & \DD{0}{-1}{0}{1}
            & $\mathsf R$ & $(-1,0,0,1)$ & \DD{-1}{0}{0}{1} \\

            $\mathsf E$ & $(1,0,-1,1)$  & \DD{1}{0}{-1}{1}
            & $\mathsf W$ & $(0,1,-1,1)$ & \DD{0}{1}{-1}{1} \\

            $\mathsf X$ & $(1,1,-1,-1)$ & \DD{1}{1}{-1}{-1}
            & & & \\
            \hline
        \end{tabular}
		\caption{
            Selected labels from $\Delta =\{-1,0,1\}^4$, their
			abbreviations, and their graphical
			representations.\\
			Arrows point towards or away from the center
			of each pixel.}
		\label{tab:directed-labels}
	\end{center}
\end{table}
\egroup

\begin{table}[t]
    \centering
    \small
    \begin{tabular}{ccc|ccc}
        \hline
        Abbreviation & Symbol & Graphical &
        Abbreviation & Symbol & Graphical \\
        \hline
        $H$      & $(1,1,0,0)$ & \WallH
        & $V$      & $(0,0,1,1)$ & \WallV \\

        $T_N$    & $(1,1,0,1)$ & \TN
        & $T_S$    & $(1,1,1,0)$ & \TS \\

        $T_E$    & $(1,0,1,1)$ & \TE
        & $T_W$    & $(0,1,1,1)$ & \TW \\

        $C_{NW}$ & $(0,1,0,1)$ & \CNW
        & $C_{NE}$ & $(1,0,0,1)$ & \CNE \\

        $C_{SW}$ & $(0,1,1,0)$ & \CSW
        & $C_{SE}$ & $(1,0,1,0)$ & \CSE \\

        $J_4$    & $(1,1,1,1)$ & \FourJ
        & $b$      & $(0,0,0,0)$ & $b$ \\
        \hline
    \end{tabular}
    \caption{Symbols of the thin-wall alphabet $\Sigma$,
        with their abbreviations and graphical
        representations. The symbol $b$ denotes
        a blank interior pixel.}
    \label{tab:thin-wall-symbols}
\end{table}

The symbol $\#$ is a boundary marker, not a letter of $\Sigma$.  Let
\[
\begin{aligned}
    A_v&=V\cup T_E\cup T_W \cup J_4,
    & C_v&=T_N A_v^+ T_S,\\
    A_h&=H\cup T_N\cup T_S\cup J_4,
    & C_h&=T_W A_h^+ T_E.
\end{aligned}
\]

Thus $C_v$ and $C_h$ describe maximal
vertical and horizontal wall segments,
respectively, before any resolution is chosen.
Both kinds of segments continue through
four-way junctions. Segments without
lateral junctions are also allowed.

We additionally impose the following restrictions:
\begin{enumerate}
    \item In every vertical wall segment $T_NwT_S$,
    the word $w$ begins and ends with $V$ and
    does not contain any factor in
    \(
    \{T_E,J_4\}^2 \cup \{T_W,J_4\}^2.
    \)
    \item In every horizontal wall segment $T_WwT_E$,
    the word $w$ begins and ends with $H$
    and does not contain any factor in
    \(
    \{T_N,J_4\}^2 \cup \{T_S,J_4\}^2.
    \)
\end{enumerate}
These restrictions prevent consecutive junctions with branches on the same side of a wall  segment, while allowing consecutive junctions with branches on opposite sides. In the following expressions, $C_v$ and $C_h$ denote these restricted wall-segment languages.

The regular expressions for internal columns and internal rows are
\begin{equation}\label{eq:thin-interior-expressions}
    \begin{aligned}
        R_v&=\#\,(H\cup C_v)\bigl(b^+(H\cup C_v)\bigr)^*\,\#,\\
        R_h&=\#\,(V\cup C_h)\bigl(b^+(V\cup C_h)\bigr)^*\,\#.
    \end{aligned}
\end{equation}
For example, an internal column consists of isolated horizontal-wall pixels and complete vertical wall segments, separated by nonempty runs of $b$'s.  The interpretation of an internal row is symmetric.

The top and bottom rows and the left and right columns satisfy,
respectively,
\begin{equation}\label{eq:thin-boundary-expressions}
    \begin{aligned}
        &B_N&=&\;\#\,C_{NW}\,H^+(T_NH^+)^*C_{NE}\,\#,\\
        &B_S&=&\;\#\,C_{SW}\,H^+(T_SH^+)^*C_{SE}\,\#,\\
        &B_W&=&\;\#\,C_{NW}\,V^+(T_WV^+)^*C_{SW}\,\#,\\
        &B_E&=&\;\#\,C_{NE}\,V^+(T_EV^+)^*C_{SE}\,\#.
    \end{aligned}
\end{equation}

\begin{proposition}\label{prop:fp-regex}
	A picture $p\in\Sigma^{m,n}$ belongs to $L_{\mathrm{fp}}$ if and only if its first and
	last rows satisfy $B_N$ and $B_S$, its first and last columns satisfy $B_W$ and $B_E$,
	and its remaining rows and columns satisfy $R_h$ and $R_v$, respectively.
\end{proposition}

\begin{proof}
We use that no cell of a picture satisfying (d) and (e) has three or more joined
sides (Observation~\ref{obs:three-sides}).

($\Leftarrow$)
Suppose that the rows and columns of $p$ satisfy the expressions.
In an internal row, each segment $C_h$ has matching
horizontal connections between consecutive pixels, and
no connection pointing outwards at its two ends
($\ell=0$ for $T_W$, $r=0$ for $T_E$).
The remaining pixels are isolated $V$ symbols and blank
pixels, none of which has horizontal connections.
Together with the symmetric property of columns and
the contour expressions, this gives (a), (b) and (c), since $B_N$, $B_S$, $B_W$ and $B_E$ place the corner symbols exactly at the four corners.
Two horizontally adjacent nonblank pixels lie in the
same segment $C_h$ or in a contour row, hence form a joined pair;
columns are symmetric, so (d) holds.

For (e), suppose that a cell with upper-left position $x$ and
lower-left position $x'$ has four joined sides.
Then $x$ and $x'$ are consecutive pixels of one vertical
segment $T_NwT_S$, or of the left contour column,
and both have $r=1$.
In the former case, if $x=T_N$, then $x'$ is the first
letter of $w$, which is $V$, with $r=0$.
Otherwise, $x\in\{T_W,J_4\}$, and $x'$ is either in
$\{T_W,J_4\}$, giving a forbidden factor, or is $T_S$,
contradicting the requirement that $w$ ends with $V$.
In the left contour column,
consecutive symbols with $r=1$ are excluded by $B_W$.

($\Rightarrow$)
Let $p\in L_{\mathrm{fp}}$, i.e., assume (a)--(e), and consider an internal row.
By (d), each maximal sequence of consecutive nonblank pixels in the row
consists of joined pairs; by (a) and (b), the first pixel
of each sequence has $\ell=0$ and the last has $r=0$.
A sequence of length one is a non-corner symbol with
$\ell=r=0$, i.e., $V$.
In a longer sequence, the first pixel is a non-corner
symbol with $\ell=0$ and $r=1$, i.e., $T_W$;
the last is $T_E$; and the inner pixels have
$\ell=r=1$, i.e., belong to $A_h$.
If the pixel $y$ following $T_W$ were not $H$, it would
have $u=1$ or $d=1$, including the case $y=T_E$.
Since $T_W$ has $u=d=1$, the cell immediately above or
below the pair formed by $T_W$ and $y$ would have
at least three joined sides, which is impossible.
The same argument requires an $H$ immediately before
$T_E$ and excludes two consecutive junctions with
branches on the same side.
Thus the row satisfies $R_h$, including its additional
restrictions.
Columns are symmetric.

By (c) and (d), the first row is a single sequence of
nonblank pixels from $C_{NW}$ to $C_{NE}$, whose
consecutive pixels form joined pairs.
By (a), (b) and (d), its inner symbols have $\ell=r=1$
and $u=0$, i.e., are $H$ or $T_N$.
The three-sides argument separates the $T_N$'s from
each other and from the corners by at least one $H$,
and also excludes adjacent corner pixels.
Thus the row satisfies $B_N$, and similarly for the
other sides.
\end{proof}

\end{document}